\documentclass[aps,prfluids,10pt,reprint, onecolumn]{revtex4-2}

\usepackage[normalem]{ulem}
\usepackage{bm}
\usepackage[dvipsnames]{xcolor}
\usepackage{graphicx}
\usepackage{amsmath}
\usepackage[T1]{fontenc}
\usepackage[english]{babel}
\usepackage[utf8]{inputenc}
\usepackage[colorlinks=true, allcolors=blue]{hyperref}
\usepackage{ulem}

\DeclareMathOperator{\St}{St}
\DeclareMathOperator{\Ro}{Ro}
\renewcommand{\Re}{\operatorname{Re}}\renewcommand{\vec}[1]{\boldsymbol{\mathbf{#1}}}
\graphicspath{{figures/}}

\usepackage{xcolor}
\usepackage[most]{tcolorbox}
\usepackage{etoolbox}

\definecolor{pvcolor}{RGB}{255,0,0} 
\definecolor{newpccolor}{RGB}{0,0,255}

\usepackage{marginnote}
\reversemarginpar   

\DeclareRobustCommand{\nuevo}[1]{\textcolor{black}{#1}}

\newlength{\pvparindent}
\AtBeginDocument{\setlength{\pvparindent}{\parindent}}

\newtcolorbox{pvblock}[1][]{
  enhanced,
  breakable,
  frame hidden,
  interior hidden,
  boxsep=0pt,
  left=0pt,right=0pt,top=0pt,bottom=0pt,
  borderline west={1.2pt}{-10pt}{pvcolor},
  coltext=pvcolor,
  before skip=\parskip,
  after skip=\parskip,
  parbox=false,
  after upper=\par,
  before=\par\addvspace{\parskip},
  after=\par\addvspace{\parskip},
  before upper={%
    \setlength{\parindent}{\pvparindent}%
    \everypar{\setbox0=\lastbox\indent\everypar{}}%
  },
  overlay unbroken and first={%
    \ifstrempty{#1}{}{%
      \node[
        anchor=north east,
        font=\scriptsize\sffamily,
        text=pvcolor
      ] at ([xshift=-1.4em,yshift=0.2ex]frame.north west) {\shortstack[r]{#1}};
    }%
  },
  overlay first={%
    \ifstrempty{#1}{}{%
      \node[
        anchor=north east,
        font=\scriptsize\sffamily,
        text=pvcolor
      ] at ([xshift=-1.4em,yshift=0.2ex]frame.north west) {\shortstack[r]{#1}};
    }%
  },
}

\newtcolorbox{newpcblock}[1][]{
  enhanced,
  breakable,
  frame hidden,
  interior hidden,
  boxsep=0pt,
  left=0pt,right=0pt,top=0pt,bottom=0pt,
  borderline west={1.2pt}{-10pt}{newpccolor},
  coltext=newpccolor,
  before skip=\parskip,
  after skip=\parskip,
  parbox=false,
  before upper={%
    \setlength{\parindent}{\pvparindent}%
    \everypar{\setbox0=\lastbox\indent\everypar{}}%
  },
  overlay unbroken and first={%
    \ifstrempty{#1}{}{%
      \node[
        anchor=north east,
        font=\scriptsize\sffamily,
        text=newpccolor,
        align=right,
      ] at ([xshift=-1.4em,yshift=0.2ex]frame.north west) {\shortstack[r]{#1}};
    }%
  },
  overlay first={%
    \ifstrempty{#1}{}{%
      \node[
        anchor=north east,
        font=\scriptsize\sffamily,
        text=newpccolor,
        align=right,
      ] at ([xshift=-1.4em,yshift=0.2ex]frame.north west) {\shortstack[r]{#1}};
    }%
  },
}

\begin{document}
\title{Inertial particle turbulent settling under mean flow geometry effects} 

\author{Manuel Noseda}
\thanks{These authors contributed equally to this work.}
\affiliation{Universidad de Buenos Aires (UBA), Facultad de Ciencias Exactas y Naturales, Departamento de F\'{\i}sica, Ciudad Universitaria, 1428 Buenos Aires, Argentina}
\affiliation{CONICET-UBA, Instituto de F\'{\i}sica Interdisciplinaria y Aplicada (INFINA), Ciudad Universitaria, 1428 Buenos Aires, Argentina}

\author{Bernardo Espa\~nol}
\thanks{These authors contributed equally to this work.}
\affiliation{Universidad de Buenos Aires (UBA), Facultad de Ciencias Exactas y Naturales, Departamento de F\'{\i}sica, Ciudad Universitaria, 1428 Buenos Aires, Argentina}
\affiliation{CONICET-UBA, Instituto de F\'{\i}sica Interdisciplinaria y Aplicada (INFINA), Ciudad Universitaria, 1428 Buenos Aires, Argentina}

\author{Mat\'{\i}as Aguirre}
\affiliation{Inst. Nac. de Tecnología Industrial (INTI), Inst. de la Calidad Ind. (INCALIN - UNSAM), Buenos Aires, Argentina}

\author{Gonzalo Alvarez}
\affiliation{Universidad de Buenos Aires (UBA), Facultad de Ciencias Exactas y Naturales, Departamento de F\'{\i}sica, Ciudad Universitaria, 1428 Buenos Aires, Argentina}
\affiliation{CONICET-UBA, Instituto de F\'{\i}sica Interdisciplinaria y Aplicada (INFINA), Ciudad Universitaria, 1428 Buenos Aires, Argentina}

\author{Azul Brigante}
\affiliation{Universidad de Buenos Aires (UBA), Facultad de Ciencias Exactas y Naturales, Departamento de F\'{\i}sica, Ciudad Universitaria, 1428 Buenos Aires, Argentina}
\affiliation{CONICET-UBA, Instituto de F\'{\i}sica Interdisciplinaria y Aplicada (INFINA), Ciudad Universitaria, 1428 Buenos Aires, Argentina}

\author{Constanza Ferrer}
\affiliation{Universidad de Buenos Aires (UBA), Facultad de Ciencias Exactas y Naturales, Departamento de F\'{\i}sica, Ciudad Universitaria, 1428 Buenos Aires, Argentina}
\affiliation{CONICET-UBA, Instituto de F\'{\i}sica Interdisciplinaria y Aplicada (INFINA), Ciudad Universitaria, 1428 Buenos Aires, Argentina}

\author{Joaqu\'{\i}n Cullen}
\affiliation{Universidad de San Andrés, Buenos Aires, Argentina}

\author{Manuel Delgado}
\affiliation{Universidad de Buenos Aires (UBA), Facultad de Ciencias Exactas y Naturales, Departamento de F\'{\i}sica, Ciudad Universitaria, 1428 Buenos Aires, Argentina}
\affiliation{CONICET-UBA, Instituto de F\'{\i}sica Interdisciplinaria y Aplicada (INFINA), Ciudad Universitaria, 1428 Buenos Aires, Argentina}

\author{Gast\'on Fainsod}
\affiliation{Universidad de Buenos Aires (UBA), Facultad de Ciencias Exactas y Naturales, Departamento de F\'{\i}sica, Ciudad Universitaria, 1428 Buenos Aires, Argentina}
\affiliation{CONICET-UBA, Instituto de F\'{\i}sica Interdisciplinaria y Aplicada (INFINA), Ciudad Universitaria, 1428 Buenos Aires, Argentina}

\author{Ignacio Hernando}
\affiliation{Universidad de Buenos Aires (UBA), Facultad de Ciencias Exactas y Naturales, Departamento de F\'{\i}sica, Ciudad Universitaria, 1428 Buenos Aires, Argentina}
\affiliation{CONICET-UBA, Instituto de F\'{\i}sica Interdisciplinaria y Aplicada (INFINA), Ciudad Universitaria, 1428 Buenos Aires, Argentina}

\author{In\'es Llorca}
\affiliation{Universidad de Buenos Aires (UBA), Facultad de Ciencias Exactas y Naturales, Departamento de F\'{\i}sica, Ciudad Universitaria, 1428 Buenos Aires, Argentina}
\affiliation{CONICET-UBA, Instituto de F\'{\i}sica Interdisciplinaria y Aplicada (INFINA), Ciudad Universitaria, 1428 Buenos Aires, Argentina}

\author{Gabriel Marchetti}
\affiliation{Universidad de Buenos Aires (UBA), Facultad de Ciencias Exactas y Naturales, Departamento de F\'{\i}sica, Ciudad Universitaria, 1428 Buenos Aires, Argentina}
\affiliation{CONICET-UBA, Instituto de F\'{\i}sica Interdisciplinaria y Aplicada (INFINA), Ciudad Universitaria, 1428 Buenos Aires, Argentina}

\author{Luc\'{\i}a Mazaira}
\affiliation{Universidad de Buenos Aires (UBA), Facultad de Ciencias Exactas y Naturales, Departamento de F\'{\i}sica, Ciudad Universitaria, 1428 Buenos Aires, Argentina}
\affiliation{CONICET-UBA, Instituto de F\'{\i}sica Interdisciplinaria y Aplicada (INFINA), Ciudad Universitaria, 1428 Buenos Aires, Argentina}

\author{Federico Mosca}
\affiliation{Universidad de Buenos Aires (UBA), Facultad de Ciencias Exactas y Naturales, Departamento de F\'{\i}sica, Ciudad Universitaria, 1428 Buenos Aires, Argentina}
\affiliation{CONICET-UBA, Instituto de F\'{\i}sica Interdisciplinaria y Aplicada (INFINA), Ciudad Universitaria, 1428 Buenos Aires, Argentina}

\author{Luc\'{\i}a Novacovsky}
\affiliation{Universidad de Buenos Aires (UBA), Facultad de Ciencias Exactas y Naturales, Departamento de F\'{\i}sica, Ciudad Universitaria, 1428 Buenos Aires, Argentina}
\affiliation{CONICET-UBA, Instituto de F\'{\i}sica Interdisciplinaria y Aplicada (INFINA), Ciudad Universitaria, 1428 Buenos Aires, Argentina}

\author{Mat\'{\i}as Ramdan}
\affiliation{Universidad de Buenos Aires (UBA), Facultad de Ciencias Exactas y Naturales, Departamento de F\'{\i}sica, Ciudad Universitaria, 1428 Buenos Aires, Argentina}
\affiliation{CONICET-UBA, Instituto de F\'{\i}sica Interdisciplinaria y Aplicada (INFINA), Ciudad Universitaria, 1428 Buenos Aires, Argentina}

\author{Melisa Y. Vinograd}
\affiliation{Universidad de San Andrés, Buenos Aires, Argentina}
\affiliation{Universidad de Buenos Aires (UBA), Facultad de Ciencias Exactas y Naturales, Departamento de F\'{\i}sica, Ciudad Universitaria, 1428 Buenos Aires, Argentina}

\author{Pablo Cobelli}
\email{cobelli@df.uba.ar}
\affiliation{Universidad de Buenos Aires (UBA), Facultad de Ciencias Exactas y Naturales, Departamento de F\'{\i}sica, Ciudad Universitaria, 1428 Buenos Aires, Argentina}
\affiliation{CONICET-UBA, Instituto de F\'{\i}sica Interdisciplinaria y Aplicada (INFINA), Ciudad Universitaria, 1428 Buenos Aires, Argentina}

\author{Pablo Mininni}
\email{mininni@df.uba.ar}
\affiliation{Universidad de Buenos Aires (UBA), Facultad de Ciencias Exactas y Naturales, Departamento de F\'{\i}sica, Ciudad Universitaria, 1428 Buenos Aires, Argentina}
\affiliation{CONICET-UBA, Instituto de F\'{\i}sica Interdisciplinaria y Aplicada (INFINA), Ciudad Universitaria, 1428 Buenos Aires, Argentina}

\author{Martín Obligado}
\email{martin.obligado@centralelille.fr}
\affiliation{Univ.~Lille, CNRS, ONERA, Arts et Metiers Institute of Technology, Centrale Lille, UMR 9014-LMFL-Laboratoire de M\'ecanique des Fluides de Lille - Kamp\'e de F\'eriet, F-59000 Lille, France}
\affiliation{Institut universitaire de France (IUF), Paris, France}

\begin{abstract}
The settling of inertial particles in turbulent flows can be strongly affected by persistent large-scale circulations. We investigate this effect by combining a large number of experiments in a von Kármán flow with direct numerical simulations of particle-laden Taylor-Green turbulence, spanning broad ranges of particle inertia and gravity. Settling evolves from enhancement towards hindrance with increasing Stokes-Rouse number, although differences between the two flows reveal the influence of the large-scale geometry. This influence can be characterized through the orientation statistics of particle trajectories. Increasing inertia and gravitational drift progressively align particle motion with gravity, and reduce its coupling to the coherent carrier-flow structures. A statistical model based on the mean particle drift and the amplitude and anisotropy of its velocity fluctuations quantitatively reproduces the measured orientation distributions in both experiments and simulations. Furthermore, the particle-velocity fluctuation amplitude in the simulations is related to a crossing length determined by the particle response and the Eulerian correlation length scale of the carrier flow, yielding a predictive description of the mean trajectory orientation. These results connect turbulent settling to the geometrical sampling of coherent flow structures by inertial particles.
\end{abstract}

\maketitle

\section{Introduction}
\label{sec:S1}

The settling of inertial particles in turbulent flows is a fundamental
problem in fluid mechanics with direct implications for a broad range of
environmental, geophysical, and industrial applications, including
sediment transport, rain formation, atmospheric pollutant dispersion,
spray combustion, chemical reactors, and particle separation
technologies \cite{Balachandar2010,Brandt2022,Caponni_2026}. In many of these systems,
the carrier flow is strongly inhomogeneous and contains persistent
large-scale recirculations, shear layers, or coherent vortical
structures. Examples include stirred tanks, bubble columns, atmospheric
vortices, and swirling industrial mixers, where gravity, turbulence, and
organized flow structures jointly influence particle residence times,
mixing, and transport. Understanding how such large-scale organization
modifies particle settling therefore remains an important problem.

In homogeneous isotropic turbulence (HIT), the settling velocity of
inertial particles has been investigated extensively in experiments,
numerical simulations, and theory. Depending on particle inertia and
turbulence intensity, turbulence can either enhance or reduce the mean
settling velocity. Enhancement is commonly associated with preferential
sweeping, whereby inertial particles preferentially sample
downward-moving fluid regions, whereas settling reduction has been
related to mechanisms including loitering, nonlinear drag, and
turbulence-induced modifications of the instantaneous particle slip
velocity \cite{Maxey1987,Good2014,Clementi2026}.
More generally,
inertial-particle transport results from the interplay of preferential
sampling, preferential concentration, sweep--stick dynamics, caustics,
and finite-Reynolds-number effects, whose relative importance depends
on both particle and flow parameters \cite{van_Hinsberg_2017,Falkinhoff_2020,Marchioli2025}. Recent work
has clarified several aspects of the transition between settling
enhancement and hindrance over broad ranges of particle inertia and
gravitational settling \cite{Clementi2026}; comprehensive reviews of
inertial-particle dynamics are given in
\cite{Brandt2022,Marchioli2025,monchaux2012analyzing}.

A central question is which dimensionless parameters organize this
transition. Particle inertia relative to the dissipative turbulent
timescale is commonly characterized by the Stokes number,
\begin{equation}
    \St=\frac{\tau_p}{\tau_\eta},
\end{equation}
where $\tau_p$ is the particle response time and $\tau_\eta$ is the
Kolmogorov time scale. The relative magnitude of gravitational settling
and turbulent velocity fluctuations can be characterized by the Rouse
number,
\begin{equation}
    \Ro=\frac{V_T}{u'},
    \label{eq:rouse}
\end{equation}
where $V_T$ is the terminal settling velocity in a quiescent fluid, and
$u'$ is the root-mean-square value of the vertical component of the velocity of the carrier flow (taken, in the case of experiments, within a region of interest, discussed in the next section). Previous
studies for dense inclusions have shown that combinations of these quantities can organize
the competition between settling enhancement and hindrance. In
particular, the product $\St\, \Ro$ has emerged as a useful parameter for
describing this transition in turbulent flows
\cite{petersen2019experimental,mora2021effect,Ferran2023}.

Whether the same description remains useful in inhomogeneous
flows is less clear. In such configurations, particles experience not
only turbulent fluctuations but also spatially organized large-scale
motion. Their inertia and gravitational drift modify the trajectories
through these structures and therefore the carrier-flow velocities
sampled along them. Consequently, the laboratory-frame settling
velocity may contain an important contribution from the
trajectory-dependent sampling of the large-scale circulation. This
couples the apparent settling modification to the geometry of the
carrier flow, and makes it difficult to separate experimentally the
effects of turbulent fluctuations from those of coherent advection.
Although particle transport has been studied in a variety of
inhomogeneous turbulent configurations, including channel flows,
boundary layers, and buoyancy-driven turbulence
\cite{Kaftori1995,Marchioli2002,Good2014}, comparatively little is known
about how persistent large-scale flow geometry affects the settling
transition itself.

This question is particularly relevant because particle statistics in
different swirling flows can display common trends despite substantial
differences in forcing and boundary conditions. Previous comparisons
between von K\'arm\'an (VK) experiments and Taylor-Green (TG)
simulations have shown similarities in inertial-particle statistics
associated with their related cellular large-scale topologies
\cite{Angriman2022,Espanol2025}. These observations motivate two
questions addressed here: whether the transition between settling
enhancement and hindrance can still be organized by $\St\, \Ro$ in the
presence of strong coherent swirling motions, and how the geometry of
the carrier flow modifies this organization. We additionally examine
whether these trends remain relevant for particles with a moderate
density ratio, with $\rho_p/\rho_f\simeq1.3$ (where $\rho_p$ is the particle mass density  and $\rho_f$ the fluid mass density), extending the comparison beyond
the very heavy particles considered in much of the classical settling
literature.

To address these questions, we combine laboratory experiments in a
turbulent VK flow with direct numerical simulations (DNS) of
particle-laden TG turbulence. The two configurations contain related
large-scale cellular structures characterized by counter-rotating
vortical motions, while differing in their forcing mechanisms,
boundaries, and detailed spatial organization
\cite{Angriman2022,Ferran2023,Espanol2025}. The experiments consider
finite-size particles with diameters from $0.25$ to $11.7$~mm and
density ratios $\rho_p/\rho_f=1.3$ and $9.5$, whereas the DNS consider a minimalist model of 
one-way-coupled point-particles with nonlinear drag spanning $1\leq \St \leq3000$ for
$\rho_p/\rho_f=1.3$ and $1\leq \St \leq10$ for
$\rho_p/\rho_f=9.6$. Together, the two datasets cover more than three
orders of magnitude in $\St \, \Ro$, and provide complementary access to
particle trajectories, settling velocities, and their relation to the
organized carrier flow.

In the experiments, particles on average settle more slowly than in quiescent
fluid, with a hindrance that is stronger at the lower forcing. The numerical
data exhibit an evolution from settling enhancement at small $\St \, \Ro$
towards weaker enhancement and settling hindrance at larger $\St \, \Ro$,
whereas the experiments show hindrance also at the smallest $\St \, \Ro$
they reach, where the simulations show enhancement. Thus, $\St \, \Ro$ remains a useful first-order organizing
parameter even in strongly inhomogeneous swirling flows and for
particles with $\rho_p/\rho_f\simeq1.3$. The data do not collapse onto
a universal curve, however, indicating that particle inertia and
gravitational settling alone do not fully characterize the influence
of the large-scale flow geometry.

We show that this additional dependence can be understood through the
orientation statistics of the particle trajectories. Increasing
inertia and gravitational drift progressively align particle motion
with gravity while reducing its alignment with the organized
carrier-flow direction. We then introduce a statistical description
in which the particle-velocity orientation is determined by the mean
particle drift and by the amplitude and anisotropy of its velocity
fluctuations. Using only the first two moments of the particle
velocity, and without adjustable parameters, the model quantitatively
reproduces the orientation statistics measured in both the experiments
and the simulations. For the numerical data, we further relate the
attenuation of the particle-velocity fluctuations to the distance
traveled relative to the surrounding fluid during an effective
particle response time. Comparing this crossing length with the
Eulerian correlation length of the carrier flow provides a predictive
description of the mean particle-trajectory orientation. These results
show that particle settling in strongly inhomogeneous turbulence
involves a geometrical sampling problem: particle parameters affect
not only the response to the local flow, but also the trajectories
through the coherent structures and hence the carrier-flow velocities
sampled by the particles.

The remainder of the paper is organized as follows.
Section~\ref{sec:S2} describes the experimental VK configuration, the
TG simulations, and the particle parameters considered in both
datasets. Section~\ref{sec:S3} presents the experimental and numerical
settling statistics and their comparison. Section~\ref{sec:dis}
examines the particle-trajectory geometry, introduces the statistical
model for the particle-velocity orientation, whereas section \ref{secV} develops the
predictive description based on the particle crossing length and the
spatial correlations of the carrier flow.
Section~\ref{sec:conclusions} summarizes the main conclusions.

\section{Experimental and numerical datasets}
\label{sec:S2}

\begin{figure}[t]
    \centering
    \includegraphics[width=1.0\linewidth]{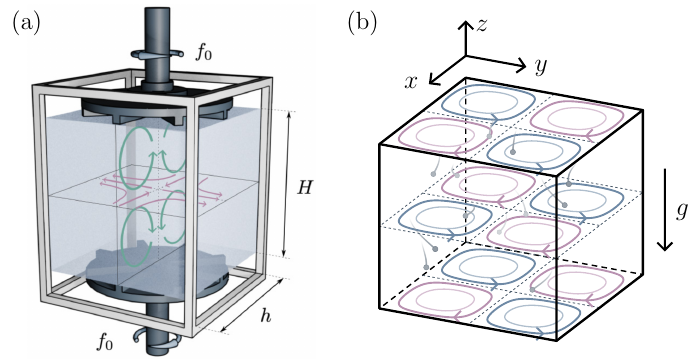}
    \caption{Schematics of the experimental and numerical configurations.
    \textbf{(a)} Von K\'arm\'an experimental setup; $f_0$ denotes the
    rotation frequency of the impellers. The arrows inside the cell
    illustrate the principal features of the mean large-scale circulation.
    \textbf{(b)} Geometry used for the Taylor--Green simulations. The
    periodic domain, a cube of side $2\pi L_0$, contains eight subcells of
    volume $(\pi L_0)^3$, each containing large-scale structures reminiscent
    of those in the VK flow. One such subcell is highlighted.
    Figure adapted from \cite{Espanol2025}.}
    \label{fig:datasets_schemes}
\end{figure}

\subsection{Experimental dataset}
\label{sec:experimental_dataset}

The experiments are performed in the turbulent von K\'arm\'an (VK)
apparatus sketched in Fig.~\ref{fig:datasets_schemes}(a). The flow is
contained in an acrylic tank of square cross-section with dimensions
$20\times20\times50$~cm$^3$ (with $h=20$ cm). Two coaxial counter-rotating impellers are
located at the top and bottom of the tank and delimit a central region of
interest (ROI) of approximately $20\times20\times20$~cm$^3$ (with $H=20$ cm). Each
impeller consists of a disk equipped with eight straight blades. Their
counter-rotation generates two persistent large-scale recirculating cells
separated by a strong shear region around the midplane. The resulting
flow is turbulent, anisotropic, and strongly inhomogeneous, while
retaining a well-defined time-averaged large-scale circulation.

\begin{figure}
    \centering
    \includegraphics[width=\linewidth]{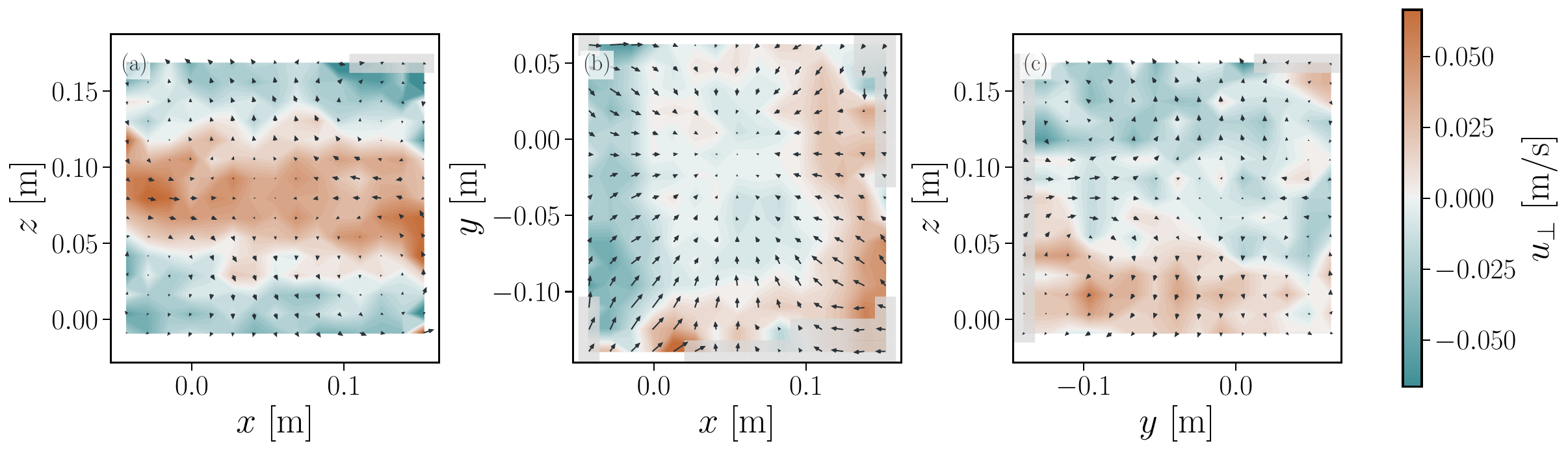}
    \caption{Mean experimental carrier-flow velocity field in the
    von K\'arm\'an apparatus. The panels show the velocity component
    perpendicular to the $xz$ \textbf{(a)}, $xy$ \textbf{(b)}, and
    $yz$ \textbf{(c)} planes, with arrows indicating the corresponding
    in-plane mean velocity components.}
    \label{fig:mean_flow_exp}
\end{figure}

The spatial organization of this circulation is illustrated in
Fig.~\ref{fig:mean_flow_exp}, where the time-averaged experimental
velocity field is projected onto the three coordinate planes. The flow
exhibits pronounced spatial variations associated with the large-scale
recirculation and the central shear region. This mean structure is
particularly relevant to the settling measurements because particles
do not necessarily sample the measurement volume uniformly. As a
result, their measured vertical velocity depends on the regions of mean circulation effectively explored along their trajectories.

Two forcing conditions are considered, corresponding to impeller
rotation frequencies of $f_0=50$ and $100~\mathrm{RPM}$, or equivalently,
$0.83$ and $1.67$~Hz. The corresponding Kolmogorov time scales are
\begin{equation}
    \tau_\eta^{\rm 50RPM}
    =
    \left(
    \frac{\nu}{\varepsilon^{\rm 50RPM}}
    \right)^{1/2}
    =
    0.010~\mathrm{s},
\end{equation}
and
\begin{equation}
    \tau_\eta^{\rm 100RPM}
    =
    0.004~\mathrm{s},
\end{equation}
where $\nu$ is the kinematic viscosity of water and $\varepsilon$ is the
mean turbulent kinetic-energy dissipation rate per unit mass. The dissipation rate is
estimated from the autocorrelation time of tracer particles, as explained in further detail in \cite{Angriman2020, Angriman2022_2}, which is consistent with the estimation that the second-order Lagrangian structure function should scale as $S_2(\tau) = C_0 \, \epsilon \, \tau$; we also checked that the value is consistent with integral scale estimates validated with DNS \cite{Angriman2022_2}, where $\varepsilon = 1.69 U^3/L$. The particle response time is estimated as
\begin{equation}
    \tau_p=\left(\frac{\rho_p}{\rho_f}+\frac12\right)\frac{d_p^2}{18\nu}
    \label{eq:st}
\end{equation}
where $d_p$ is the particle diameter and $\nu$ is the kinematic viscosity of the carrier fluid (therefore assuming a Stokes flow). The resulting Kolmogorov length scale, $\eta=( \nu^3/ \varepsilon )^{1/4}$, is 101 and 64 micrometers for 50 and 100 RPM, respectively.
The corresponding Taylor-scale Reynolds number is estimated as
\begin{equation}
    \mathrm{Re}_\lambda
    =
    \sqrt{
    15\,\frac{U^4}{\nu\varepsilon}
    }
\end{equation}
\nuevo{with $U$ the RMS velocity of the tracers.} For the two forcing conditions, this gives
\begin{equation}
    \mathrm{Re}_\lambda^{\rm 50RPM}=405,
    \qquad
    \mathrm{Re}_\lambda^{\rm 100RPM}=548.
\end{equation}

The time-averaged carrier-flow field shown in
Fig.~\ref{fig:mean_flow_exp} is measured using approximately neutrally
buoyant polyethylene close-to-tracer particles with diameters of
$250$--$300~\mu$m. Using the same definition of the Stokes number as for
the settling particles gives $\St^{\rm 50RPM}=0.6$ and $\St^{\rm 100RPM}=1.5$ for these particles.
They are used here only to estimate the time-averaged carrier-flow
field. As a reference, previous measurements in the same apparatus showed no
significant modification of the measured mean flow for approximately
neutrally buoyant particles with diameters up to $1$~mm, corresponding
to $\St\simeq8$ and $20$ at $50$ and $100$~RPM.

The inertial particles are illuminated from behind using LED panels and recorded
with two high-speed Chronos 2.1-HD cameras \nuevo{operating at $250$~Hz, except for the tracers and the $0.25$~mm particles (see below for further details), which were sampled at $500$~Hz.}
Three-dimensional trajectories are reconstructed using particle
tracking velocimetry (PTV) with the MyPTV package
\cite{Shnapp2022}. Particle velocities are obtained from the
reconstructed trajectories after Gaussian filtering with width of $2$ frames. Parallax and other possible sources of error are controlled using the methods described in \cite{Angriman2020}.

For the settling measurements, two families of inertial particles are
used. The first consists of cellulose acetate spheres with density
$\rho_p=1.3~\mathrm{g\,cm^{-3}}$ and diameters
\begin{equation}
    d_p =
    1.41,\,
    1.92,\,
    3.90,\,
    4.38,\,
    4.86,\,
    5.85,\,
    6.34,\,
    6.89,\,
    9.70,\,
    11.70
    \ {\rm mm}.
\end{equation}
The second family consists of tungsten carbide ceramic spheres with
density $\rho_p=9.5~\mathrm{g\,cm^{-3}}$ and diameter
$d_p=0.25$~mm. Both families were manufactured by Cospheric. The two particle families provide substantially
different combinations of particle inertia and gravitational settling
within the same turbulent carrier flow.

For each particle diameter and forcing condition, the turbulent flow is
first allowed to reach a statistically stationary state. The particles
are then released simultaneously from a fixed position above the
measurement region, and tracked until they leave the ROI or reach the
lower impeller. For the larger particles, with diameters equal or larger than 
$3.90~\mathrm{mm}$, ten independent particle releases are performed for
each forcing condition, whereas for the smaller particles approximately
$25$--$30$ particles are released simultaneously. The principal properties and dimensionless
parameters of the experimental particle populations are summarized in
Table~\ref{tab:drag}. 
The table lists diameters and
densities, and for the two experimental setups, $\St$, $\Ro$, their product $\St\Ro$, and characteristic Reynolds numbers. 
The experiments cover broad ranges of both $\St$
and $\Ro$, spanning more than three orders of magnitude in the combined
parameter $\St\Ro$.

\nuevo{Only the first descent of each particle through the measurement region
is analyzed. Each reconstructed trajectory is truncated before its first point
below a height threshold; the segments of particles lifted again by the lower
impeller are discarded. The mean settling velocity $W$
is the average of $-v_z$ (the vertical component of the particles instantaneous velocity) over all the retained points, and its uncertainty is
estimated by bootstrap resampling over whole segments.}

\begin{figure}
	\centering
	\includegraphics[width=\linewidth]{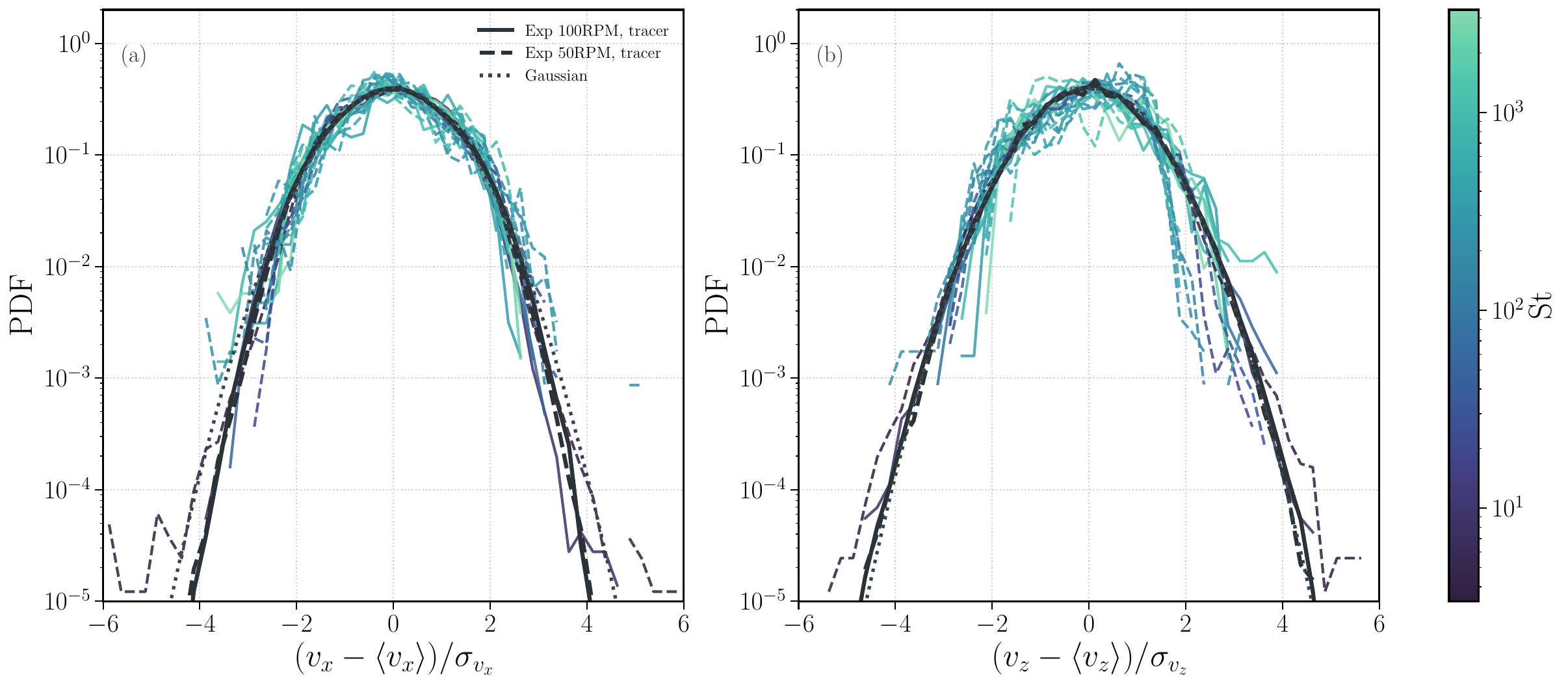}
	\caption{Experimental probability density functions (PDFs) of the standardized particle-velocity components for the different particle diameters for the $x$ and $z$ components.}
	\label{fig:pdf_vel}
\end{figure}

Fig.~\ref{fig:pdf_vel} shows the probability density functions (PDFs) of a horizontal ($\hat{x}$) and the vertical ($\hat{z}$) velocity components. To allow a direct comparison among particle populations, each component is standardized using its corresponding mean and standard deviation. Despite the substantial differences in particle diameter and inertia, the distributions display good agreement with the normal distribution.

\subsection{Numerical datasets}
\label{sec:numerical_dataset}

The numerical datasets consist of multiple direct numerical simulations
(DNSs) of particle-laden Taylor--Green (TG) turbulence. The
incompressible Navier--Stokes equations are solved in a triply periodic
cubic domain of side $2\pi L_0$, where $L_0$ defines the characteristic
large-scale length. The simulations are performed using the parallel
pseudospectral GHOST code \cite{Mininni2011,Rosenberg2020}, with
spatial resolutions of $N^3=768^3$ and $1024^3$ grid points.

To sustain the turbulent flow, an external Taylor--Green forcing
$\vec{F}$ is applied \cite{Taylor1937},
\begin{equation}
    \vec{F}
    =
    F_0
    \left[
    \sin(k_F x)\cos(k_F y)\cos(k_F z)\,\hat{x}
    -
    \cos(k_F x)\sin(k_F y)\cos(k_F z)\,\hat{y}
    \right],
\end{equation}
with forcing wavenumber $k_F=1$. Within each $(\pi L_0)^3$ subvolume
of the periodic domain (see Fig.~\ref{fig:datasets_schemes}), this forcing generates two large-scale
counter-rotating vortices together with a secondary poloidal
circulation. The geometry of the full domain and one representative
subcell are illustrated in Fig.~\ref{fig:datasets_schemes}(b).

\begin{figure}
    \centering
    \includegraphics[width=\linewidth]{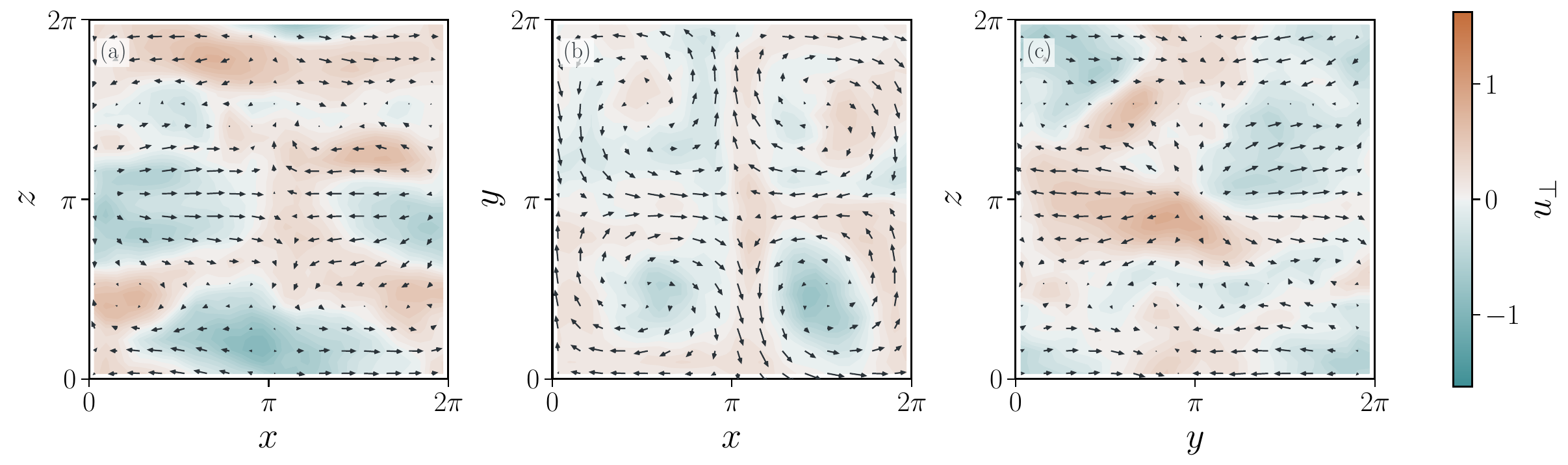}
    \caption{Mean carrier-flow velocity field in the Taylor--Green DNSs.
    The panels show the velocity component perpendicular to the $xz$
    \textbf{(a)}, $xy$ \textbf{(b)}, and $yz$ \textbf{(c)} planes,
    with arrows indicating the corresponding in-plane mean velocity
    components.}
    \label{fig:mean_flow_dns}
\end{figure}

The resulting time-averaged large-scale organization of the flow is shown in
Fig.~\ref{fig:mean_flow_dns}. Comparison with
Fig.~\ref{fig:mean_flow_exp} highlights the related cellular structure
of the TG and VK flows despite their different forcing mechanisms and
boundary conditions. Both contain persistent large-scale vortical
motions and substantial velocity components in all three directions.
An important distinction is that the full-domain periodic TG geometry contains
spatially alternating structures whose global mean vertical velocity
vanishes. Thus, the DNS retain a strongly organized large-scale flow
without the net vertical mean-flow contribution associated with the
finite VK apparatus.

The forcing amplitude $F_0$ is adjusted to obtain an RMS velocity of
order unity, while the kinematic viscosity $\nu$ is chosen such that
the smallest dynamically relevant scales are resolved in both
simulations. In particular, $\kappa\eta>1$,
where $\kappa=N/3$ is the maximum resolved wavenumber and $\eta$ is, as before, the
Kolmogorov length scale. After reaching a statistically stationary
state, each simulation is evolved for more than $15T_0$, where $T_0$
is the large-eddy turnover time. The corresponding Taylor-scale Reynolds
numbers are
\begin{equation}
    \mathrm{Re}^{768}_\lambda=334,
    \qquad
    \mathrm{Re}^{1024}_\lambda=460.
\end{equation}

Particles are represented as one-way-coupled point particles: they
respond to the instantaneous carrier flow but do not modify it. For
each combination of particle parameters, $2\times10^5$ particles are
evolved. In the $768^3$ simulations, particles with
$\rho_p/\rho_f=1.3$ have
\begin{equation}
    \St =
    1,\,
    18,\,
    40,\,
    80,\,
    160,\,
    320,\,
    640,\,
    1200,\,
    3000,
\end{equation}
whereas particles with $\rho_p/\rho_f=9.6$ have
\begin{equation}
    \St=1,\,2,\,4,\,10.
\end{equation}
In the $1024^3$ simulations, the particles have
$\rho_p/\rho_f=1.3$ and
\begin{equation}
    \St=1,\,20,\,100,\,500.
\end{equation}
The combined numerical datasets therefore range from weakly inertial
particles to particles whose response times exceed the Kolmogorov time
scale by several orders of magnitude.

The position $\vec{x}_p$ and velocity $\vec{v}_p$ of each particle
evolve according to
\begin{equation}
    \dot{\vec{x}}_p = \vec{v}_p,
    \qquad
    \dot{\vec{v}}_p
    =
    \frac{f(\mathrm{Re}_p)}{\tau_p}
    \left[
    \vec{u}(\vec{x}_p,t)-\vec{v}_p
    \right]
    -
    g \left( 1 - \frac{\rho_f}{\rho_p} \right) \,\hat{z},
\end{equation}
where $\vec{u}(\vec{x}_p,t)$ is the instantaneous carrier-fluid
velocity evaluated at the particle position, and
\begin{equation}
    \mathrm{Re}_p
    =
    \frac{
    d_p
    \left|\vec{u}(\vec{x}_p,t)-\vec{v}_p\right|
    }{\nu}
\end{equation}
is the instantaneous particle Reynolds number. 

Because a substantial part of the parameter range considered lies outside the
strict Stokes-drag regime, finite-$\mathrm{Re}_p$ effects are included
through the nonlinear Clift--Gauvin drag correction
\cite{Clift1971,Clift1978},
\begin{equation}\label{eq:NLD}
    f(\mathrm{Re}_p)
    =
    \frac{C_D\,\mathrm{Re}_p}{24}
    =
    1
    +
    0.15\,\mathrm{Re}_p^{0.687}
    +
    \frac{0.42}{24}
    \frac{\mathrm{Re}_p}
    {1+4.25\times10^4\,\mathrm{Re}_p^{-1.16}},
\end{equation}
where $C_D$ is the drag coefficient of a sphere. This correction
reduces to Stokes drag for $\mathrm{Re}_p\ll1$, and remains applicable
up to $\mathrm{Re}_p\approx3\times10^5$
\cite{Clift1978}.

The gravitational acceleration imposed in the simulations is selected
so that the Rouse numbers span values corresponding to the experimental
particle populations. This provides overlapping combinations of
particle inertia and gravitational settling while retaining the
different VK and TG large-scale flow geometries. In the DNS, the
instantaneous carrier-fluid velocity and hence the particle slip
velocity are available directly along every particle trajectory, in
addition to the particle positions and velocities.

For consistency with the nonlinear drag description used in the DNSs,
the drag coefficient associated with each experimental particle
population is evaluated as
\begin{equation}
    C_D
    =
    \frac{
    4(\rho_p-\rho_f)g d_p
    }{
    3\rho_f V_T^2
    },
\end{equation}
using the corresponding Clift--Gauvin terminal velocity $V_T$.
Table~\ref{tab:drag} lists the value of $C_D$ for each particle in the experiments using this expression.

\begin{table}
\caption{Properties and dimensionless parameters of the experimental
particle populations for the two forcing conditions: $d_p$ is the particle diameter, $\rho_p$ the particle mass density, $C_D$ the drag coefficient, $\St=\tau_p/\tau_\eta$ the Stokes
number, \nuevo{$\Ro=V_T/u'$ the Rouse number (Eq.~\ref{eq:rouse}, with the Clift--Gauvin $V_T$ and the tracer $u'=7.9$ and $13.9$~cm\,s$^{-1}$ at $50$ and $100$~RPM),} and $\Re=d_p(\varepsilon d_p/2)^{1/3}/\nu$ the particle Reynolds number based on $|\bm u-\bm v|\sim(\varepsilon R)^{1/3}$, with
$\tau_p$ and $\varepsilon$, $\tau_\eta$ as reported previously. Dimensionless values are given for experiments with $50$ and $100$ RPM.}
\centering
\label{tab:drag}
\begin{ruledtabular}
\begin{tabular}{ccccccccccc}
& & & \multicolumn{4}{c}{50 RPM} & \multicolumn{4}{c}{100 RPM} \\
$d_p$ [mm] & $\rho_p$ [$\text{g/cm}^3$] & $C_D$
& $\St$ & $\Ro$ & $\St\Ro$ & $\Re$ 
& $\St$ & $\Ro$ & $\St\Ro$ & $\Re$ \\ \hline
0.25  & 9.5 & 2.09 & 3 & 1.45 & 5 & 3
      & 8 & 0.83 & 7 & 5 \\
1.41  & 1.3 & 1.09 & 19 & 0.90 & 17 & 27
      & 48 & 0.51 & 25 & 49 \\
1.92  & 1.3 & 0.84 & 36 & 1.19 & 43 & 40
      & 89 & 0.68 & 61 & 73 \\
3.90  & 1.3 & 0.52 & 148 & 2.15 & 318 & 103
      & 367 & 1.23 & 452 & 189 \\
4.38  & 1.3 & 0.49 & 187 & 2.35 & 439 & 120
      & 463 & 1.35 & 623 & 220 \\
4.86  & 1.3 & 0.47 & 230 & 2.54 & 583 & 138
      & 571 & 1.45 & 829 & 253 \\
5.85  & 1.3 & 0.43 & 333 & 2.90 & 964 & 177
      & 827 & 1.66 & 1370 & 324 \\
6.34  & 1.3 & 0.42 & 391 & 3.06 & 1195 & 197
      & 971 & 1.75 & 1699 & 361 \\
6.89  & 1.3 & 0.41 & 462 & 3.23 & 1490 & 220
      & 1147 & 1.85 & 2119 & 403 \\
9.7   & 1.3 & 0.39 & 915 & 3.95 & 3614 & 347
      & 2273 & 2.26 & 5137 & 636 \\
11.7  & 1.3 & 0.38 & 1332 & 4.35 & 5791 & 446
      & 3307 & 2.49 & 8231 & 817 \\
\end{tabular}
\end{ruledtabular}
\end{table}

\begin{figure}[ht!]
    \centering
    \includegraphics[width=\linewidth]{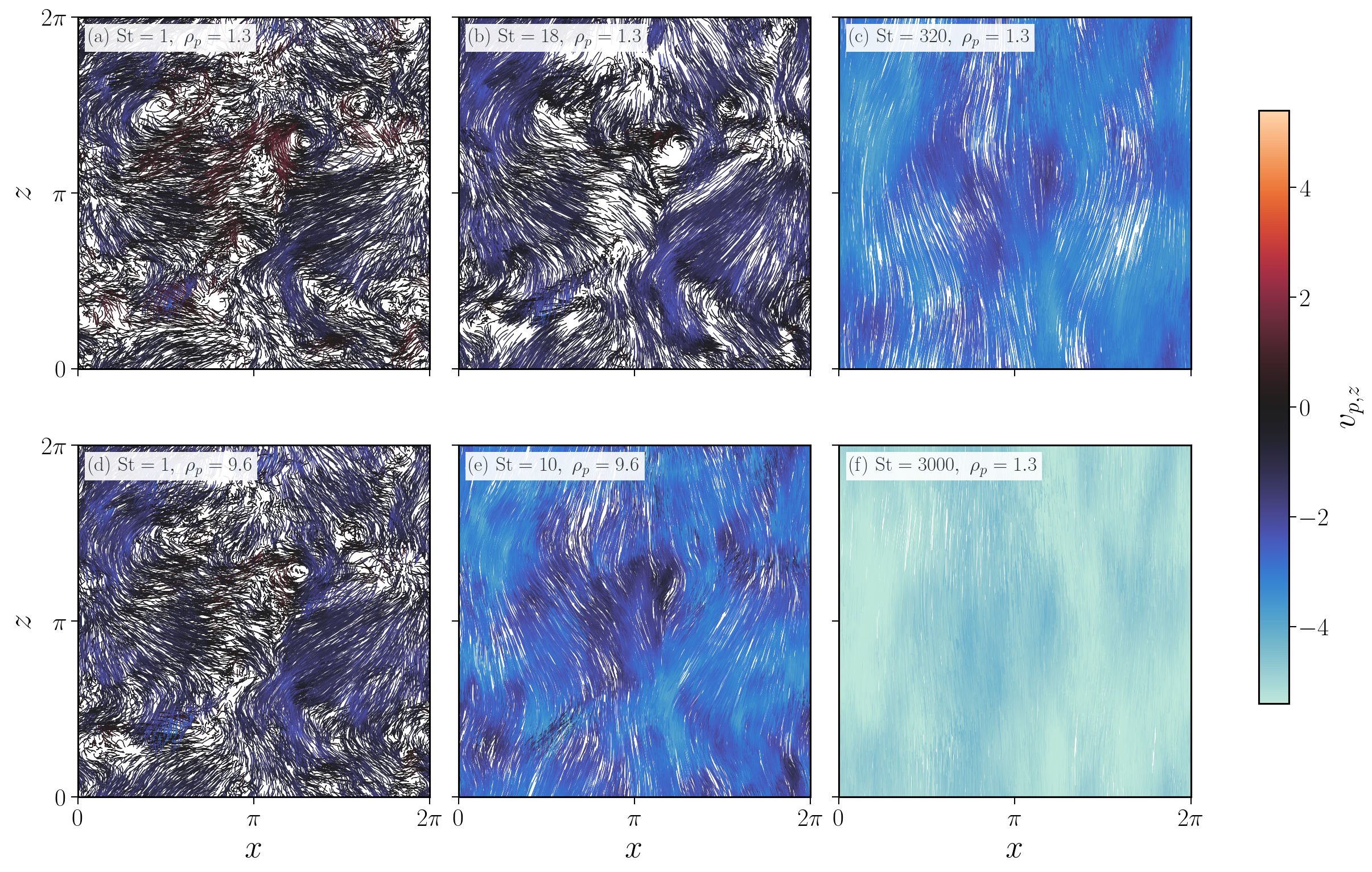}
    \caption{Instantaneous particle-velocity fields in the Taylor-Green
    DNSs, for representative combinations of particle inertia and density
    ratio. The colormap shows the vertical particle-velocity component $v_{p,z}$.
    \textbf{(a)} $St=1$, $\rho_p/\rho_f=1.3$;
    \textbf{(b)} $St=18$, $\rho_p/\rho_f=1.3$;
    \textbf{(c)} $St=320$, $\rho_p/\rho_f=1.3$;
    \textbf{(d)} $St=1$, $\rho_p/\rho_f=9.6$;
    \textbf{(e)} $St=10$, $\rho_p/\rho_f=9.6$; and
    \textbf{(f)} $St=3000$, $\rho_p/\rho_f=1.3$.
    Increasing particle inertia and gravitational drift progressively
    reduce the imprint of the large-scale vortical motion on the
    instantaneous particle velocities, and promote their alignment with
    the vertical direction.}
    \label{fig:plot_lucia}
\end{figure}

Representative instantaneous particle-velocity fields from the DNS are shown in
Fig.~\ref{fig:plot_lucia}. At small $\St$, the particle velocities
retain a pronounced imprint of the underlying TG turbulent structure and exhibit
substantial transverse motion. With increasing inertia and
gravitational drift, the velocity field becomes progressively more
vertically oriented and less aligned with the large-scale vortical
motion. Figure~\ref{fig:plot_lucia} is intended as a qualitative
illustration of this change in trajectory geometry; its statistical
evolution is quantified in Sec.~\ref{sec:dis} using the orientation of
the particle velocity relative to gravity and to the local
time-averaged carrier-flow velocity.

\section{Particle settling}
\label{sec:S3}

\subsection{Experimental particle settling in the presence of mean circulation}
\label{sec:exp_results}

We first consider the experimental measurements independently of the
numerical simulations. Our aim in this section is to quantify the departure of the
measured settling velocity from its quiescent-fluid value, and to
identify the contributions specific to the finite and strongly
inhomogeneous VK configuration.

\begin{figure}
    \centering
    \includegraphics[width=\linewidth]{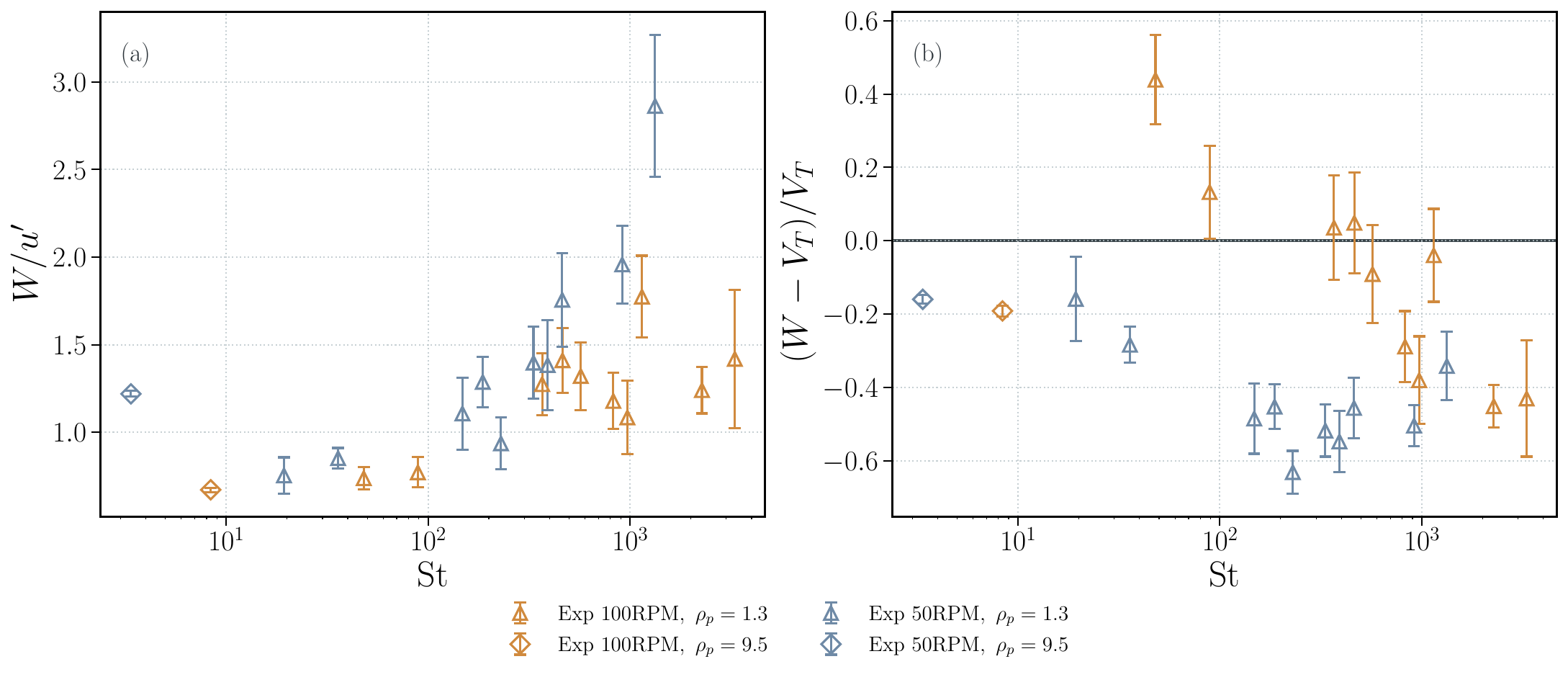}
    \caption{Experimental settling statistics.
    \textbf{(a)} Mean settling velocity $W$, normalized by the
    \nuevo{RMS vertical velocity} $u'$, as a function of the Stokes
    number.
    \textbf{(b)} Relative modification $\Delta_W=(W-V_T)/V_T$ with respect to the terminal settling velocity $V_T$ in quiescent water, with $W$ computed from the first descent of each particle.
    In all cases, positive values correspond to settling enhancement and negative to hindering.}
    \label{fig:w_stro}
\end{figure}

Figure~\ref{fig:w_stro}(a) shows the measured mean settling velocity
$W$, normalized by $u'$ (defined in section \ref{sec:S1}), as a
function of the Stokes number. The different datasets correspond to the
two forcing frequencies and the two particle densities. The magnitude
of $W/u'$ increases overall with $\St$, but the different particle
families and forcing conditions do not collapse onto a single relation (the trends with $\St \Ro$ are discussed below and can be found in figure \ref{fig:comp}).
In particular, particles with comparable $\St$ can exhibit appreciably
different normalized settling velocities, indicating that particle
inertia alone is insufficient to characterize the settling dynamics.

To quantify the modification relative to quiescent conditions,
Fig.~\ref{fig:w_stro}(b) shows
\begin{equation}
    \Delta_W
    =
    \frac{W-V_T}{V_T},
    \label{eq:exp_relative_settling}
\end{equation}
\nuevo{where $V_T$ is the terminal settling velocity in quiescent water, obtained with
the Clift--Gauvin drag correction (Sec.~\ref{sec:numerical_dataset}), and $W$, taken
positive downwards, is
computed from the first descent of each particle (Sec.~\ref{sec:experimental_dataset}).
The same quantity is used for the simulations in Sec.~\ref{sec:numerical_settling}.
In the finite VK apparatus, particles that reach the bottom of the
measurement volume can be lifted again by the lower impeller and cross the
region of interest carried by the mean circulation; restricting $W$ to the
first descent removes these segments, and therefore $W$ can be compared directly
with $V_T$. The measured values are predominantly negative. At $50$~RPM all
the populations settle more slowly than in quiescent water, with a smaller hindrance at higher forcing.}

Finally, we also assessed whether the mean carrier flow sampled by
the particles can significantly affect this comparison. As a
robustness check, we considered the mean vertical carrier-flow velocity sampled along the particle trajectories,
\begin{equation}
    U_{z,p}
    =
    \left\langle
    \overline{u}_z(\mathbf{x}_p)
    \right\rangle_p ,
\end{equation}
\nuevo{and compared $W$ with the corresponding relative particle--fluid
velocity $W-U_{z,p}$, using the points where the mean flow was measured. This
correction removes the contribution of the sampled mean circulation to the
laboratory-frame particle velocity. Although the results are not shown here,
subtracting $U_{z,p}$ does not change \nuevo{$\Delta_W$} significantly. We consequently retain the laboratory-frame velocity $W$
and use $V_T$ as the reference velocity in the remainder of the experimental
analysis.}

\subsection{Particle settling in the numerical simulations}
\label{sec:numerical_settling}

The DNSs provide a complementary view of the settling dynamics. The
TG flow retains persistent spatially organized
large-scale structures (see Fig.~\ref{fig:mean_flow_dns}), but its global
mean vertical velocity (over several ``cells'') vanishes. The simulations, with periodic boundary conditions, also allow particles to settle for longer. 
The simulations therefore allow us to
examine settling in an organized inhomogeneous flow without some of the net
vertical mean-flow contributions present in the finite VK apparatus.
They also extend substantially the accessible range of particle
inertia.

\begin{figure}
    \centering
    \includegraphics[width=.9\linewidth]{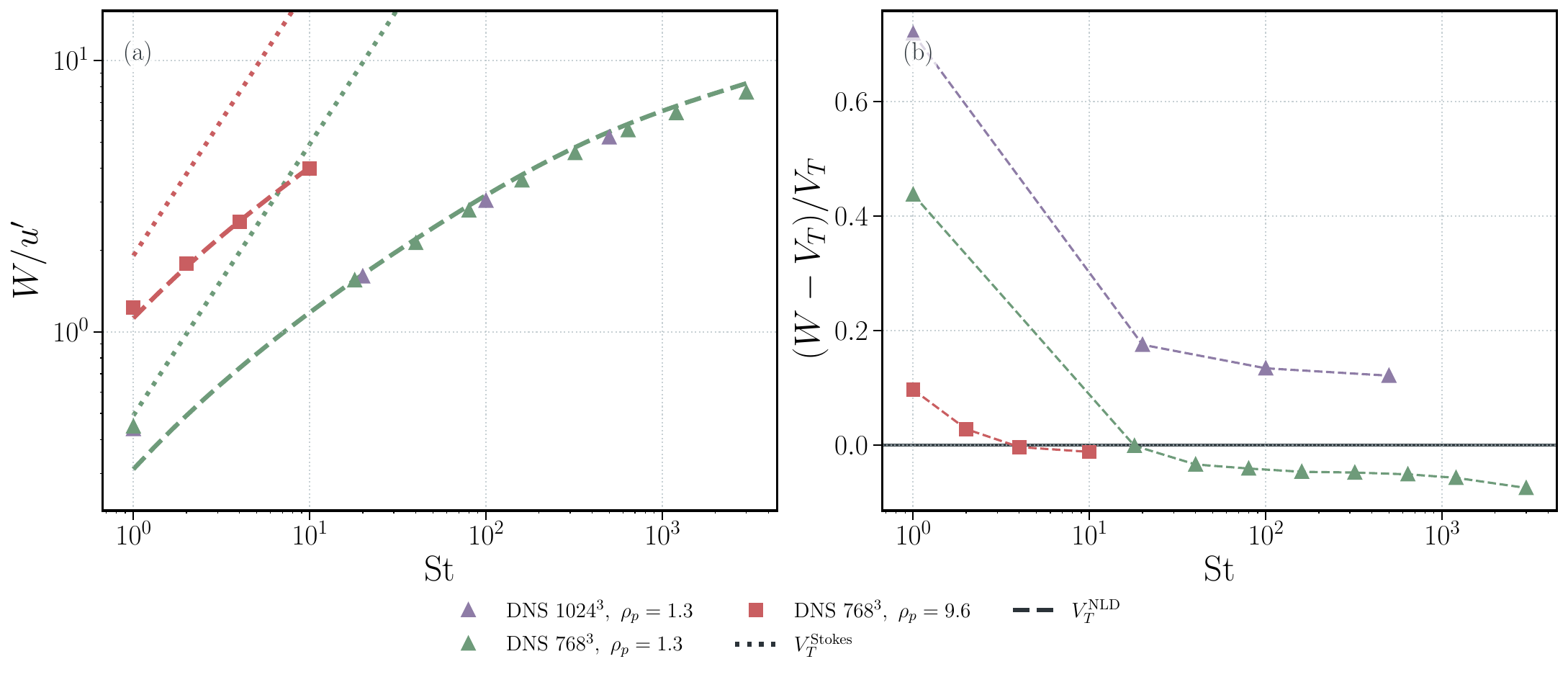}
    \caption{Settling statistics obtained from the DNSs.
    \textbf{(a)} Magnitude of the mean vertical particle velocity $|W|$,
    normalized by the \nuevo{RMS vertical velocity} $u'$, as a
    function of the Stokes number. The dotted and dashed lines indicate
    the corresponding quiescent-fluid predictions obtained using
    Stokes drag, $V_T^{\rm Stokes}$, and the nonlinear Clift--Gauvin
    drag correction, $V_T^{\rm NLD}$, respectively.
    \textbf{(b)} Relative settling modification
    \nuevo{$\Delta_W=(W-V_T^{\rm NLD})/V_T^{\rm NLD}$}
    as a function of the Stokes number. Positive and negative values
    indicate settling enhancement and reduction, respectively.}
    \label{fig:dns_settling}
\end{figure}

Figure~\ref{fig:dns_settling}(a) shows the magnitude of the mean
vertical particle velocity, $|W|$, normalized by $u'$, as a function
of $\St$. Two quiescent-fluid predictions are shown for reference. The
first is the Stokes terminal velocity, \nuevo{$V_T^{\rm Stokes}=(\rho_p/\rho_f-1)\,g\,d_p^2/(18\nu)$,}
whereas $V_T^{\rm NLD}$ is obtained using the nonlinear Clift--Gauvin
drag correction introduced in Eq.~\ref{eq:NLD}. The
two predictions increasingly diverge with $\St$, demonstrating the
importance of finite-particle-Reynolds-number effects over a substantial
part of the parameter range. In particular, the Stokes approximation
increasingly overpredicts the quiescent settling velocity of the particles with more inertia.

The simulated particle velocities do not simply follow the corresponding
quiescent-fluid predictions. For the $768^3$ simulations with
$\rho_p/\rho_f=1.3$, $|W|$ initially exceeds $V_T^{\rm NLD}$,
indicating settling enhancement. The difference decreases with
increasing $\St$, and the largest-$\St$ particles settle slightly more
slowly than predicted in a quiescent fluid. The
$\rho_p/\rho_f=9.6$ particles also approach the nonlinear-drag
prediction over the more restricted range of $\St$ considered. Finally, the
$1024^3$ dataset remains above $V_T^{\rm NLD}$ for all cases shown,
although the relative enhancement decreases markedly with increasing
particle inertia.
This behavior is quantified in Fig.~\ref{fig:dns_settling}(b) using
\nuevo{the same relative modification
$\Delta_W$ as in the experiments [Eq.~(\ref{eq:exp_relative_settling})],
with $W$ the mean settling velocity of all the particles in the statistically
stationary state, taken positive downwards.}

As in the experiments discussed before, positive values correspond to settling enhancement, and negative values
to settling reduction. All three numerical datasets show an overall
decrease of $\Delta_W$ with increasing $\St$. For the
$768^3$, $\rho_p/\rho_f=1.3$ dataset,
$\Delta_W$ eventually becomes negative. The
$\rho_p/\rho_f=9.6$ cases approach values close to zero, whereas the
$1024^3$ cases remain in the enhancement regime over the range
considered.

The different numerical datasets do not collapse when represented as a
function of $\St$. This is expected because $\St$ measures the particle
response time relative to the Kolmogorov time scale but does not
independently characterize the gravitational drift relative to the
turbulent velocity fluctuations. To account for both effects, we next
examine the settling modification in terms of the combined parameter
$\St\Ro$, which also provides a common framework for comparing the
experimental and numerical datasets.

\subsection{Comparison of experimental and numerical settling velocities}
\label{sec:comp}

We now compare the experimental and numerical settling statistics.
The VK and TG configurations differ in their forcing and boundary
conditions, but both contain persistent large-scale cellular motions.
Together, the datasets also span broad ranges of particle inertia and
gravitational drift. This comparison allows us to assess whether
including the latter through a Rouse number dependency improves the trends 
obtained using $\St$ alone.

\begin{figure}
    \centering
    \includegraphics[width=.9\linewidth]{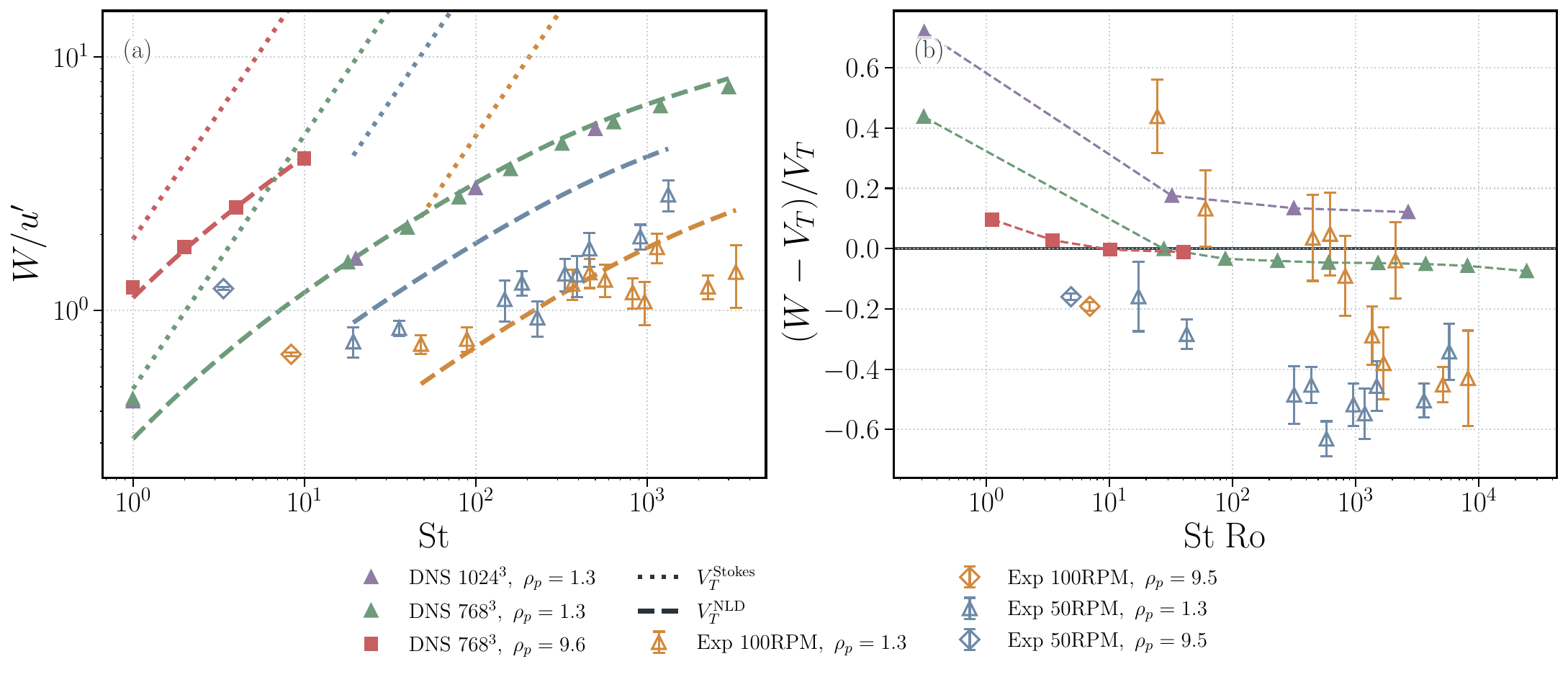}
    \caption{
    \textbf{(a)} Mean vertical particle velocity for the simulations and
    experiments, normalized by the \nuevo{RMS vertical velocity}
    $u'$, as a function of the Stokes number. The dotted and
    dashed lines indicate the corresponding quiescent-fluid
    predictions obtained using Stokes drag and the nonlinear
    Clift--Gauvin drag correction, respectively.
    \textbf{(b)} Relative settling modification for the simulations and
    experiments as a function of $\St\Ro$. Positive and negative values indicate
    settling enhancement and reduction, respectively, relative to the
    corresponding reference velocity.}
    \label{fig:comp}
\end{figure}

Figure~\ref{fig:comp}(a) compares the mean vertical particle velocity,
normalized by $u'$, across all experimental and numerical datasets.
The magnitude of the normalized settling velocity increases overall
with $\St$, but the individual datasets remain clearly separated.
Particles with comparable $\St$ can exhibit substantially different
settling velocities, particularly across different density ratios and
forcing conditions. The Stokes number alone therefore does not organize
the combined dataset.

The quiescent-fluid predictions in Fig.~\ref{fig:comp}(a) also
emphasize the importance of nonlinear drag. The Stokes and nonlinear
predictions diverge progressively as particle inertia increases, and
the Stokes approximation becomes inadequate over a substantial part of
the explored parameter range. The nonlinear-drag prediction is
therefore used as the quiescent-fluid reference for the DNSs.

\nuevo{Figure~\ref{fig:comp}(b) shows the relative settling modification
$\Delta_W$ [Eq.~(\ref{eq:exp_relative_settling})] as a function of $\St\Ro$ for
both datasets, with $V_T$ given in both cases by the Clift--Gauvin drag correction.
In both cases the ordinate measures a fractional departure from the quiescent-fluid prediction, although
the experimental quantity additionally contains the effect of inhomogeneous sampling.
Despite this difference, the combined datasets display an overall
organization with $\St\Ro$. At small $\St\Ro$, primarily covered by
the DNSs, the settling velocity is enhanced relative to the quiescent
reference. This enhancement decreases with increasing $\St\Ro$, and
the modification approaches zero or becomes negative at larger values.
The experimental data occupy predominantly this intermediate- to
large-$\St\Ro$ range, and mostly exhibit settling reductions. At $50$~RPM
these reductions are substantially larger than those found
in the DNSs at comparable $\St\Ro$, whereas at $100$~RPM
the experimental values lie closer to the numerical ones.}

The organization by $\St\Ro$ is nevertheless not a universal collapse.
Appreciable differences remain between datasets at comparable
$\St\Ro$, both in the magnitude and, in some cases, the sign of the
settling modification. Thus, $\St\Ro$ captures an important part of
the competition between particle inertia, gravitational drift, and
turbulent velocity fluctuations, but does not uniquely determine the
settling response in these inhomogeneous flows.

The remaining differences point to the role of the spatial organization
of the carrier flow. Neither $\St$ nor $\St\Ro$ contains information
about how particle trajectories intersect and sample the persistent
large-scale structures. In the following section, we therefore examine
the particle-trajectory geometry directly, focusing on the orientation
of the particle velocity relative to gravity and to the organized
carrier-flow motion.

\section{Orientation of the settling trajectories}
\label{sec:dis}

The results of Sec.~\ref{sec:S3} show a tendency from
settling enhancement towards settling hindrance with increasing
$\St\Ro$, while also demonstrating that $\St\Ro$ does not produce a
universal collapse. The remaining differences are particularly
relevant when comparing the VK experiments and TG simulations, which
contain related large-scale cellular structures but differ in their
detailed geometry. We therefore examine the competition between
gravitational settling and large-scale advection by considering the
orientation of the particle trajectories.

\begin{figure}
    \centering
    \includegraphics[width=\linewidth]{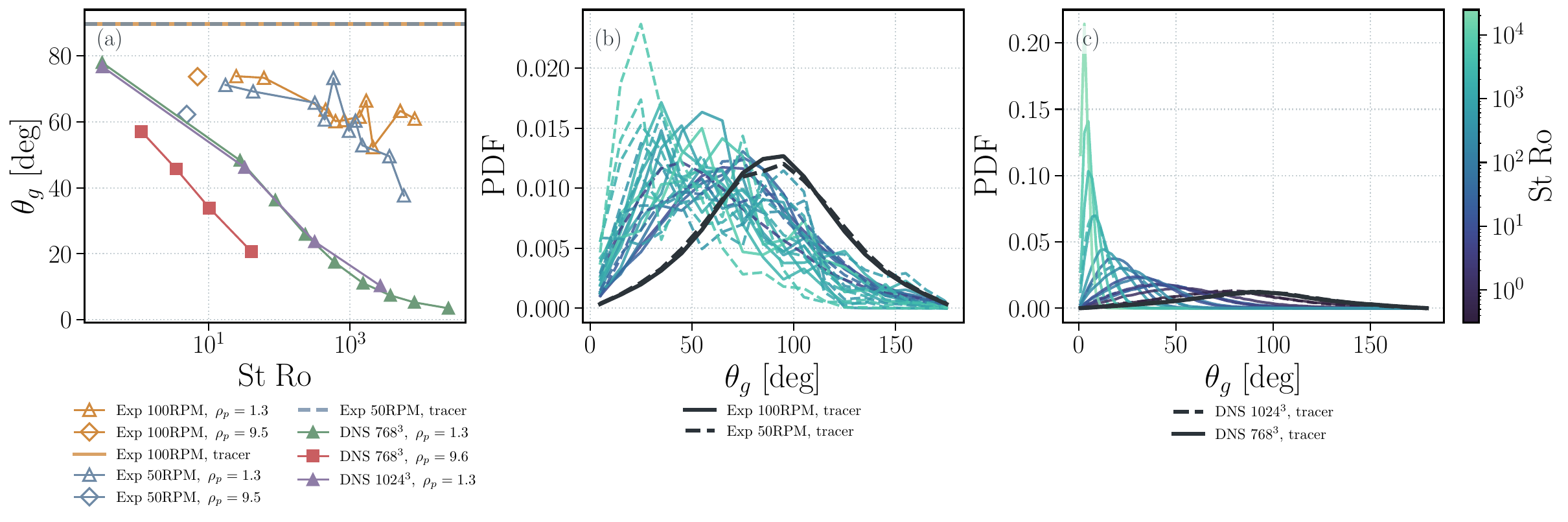}
    \caption{Orientation of the particle velocity relative to gravity.
    \textbf{(a)} Mean angle
    $\theta_g=\angle(\mathbf{v}_p,\mathbf{g})$ as a function of
    $\St\Ro$ for experiments and simulations.
    \textbf{(b)} Probability density functions of $\theta_g$ for the
    experimental particle populations.
    \textbf{(c)} Probability density functions of $\theta_g$ for the
    numerical particle populations, with the corresponding $\St\Ro$
    indicated by the colormap. Numerical and laboratory tracer statistics are included
    as a reference.}
    \label{fig:angle_gravity}
\end{figure}

Figure~\ref{fig:angle_gravity} characterizes the orientation of the
instantaneous particle velocity relative to gravity through
\begin{equation}
    \theta_g= \langle \angle(\mathbf{v}_p,\mathbf{g}) \rangle.
\end{equation}
The mean angle is shown as a function of $\St\Ro$ in
Fig.~\ref{fig:angle_gravity}(a). The tracer populations provide a
reference for flow-dominated motion: their mean angles remain far from
zero, reflecting trajectories governed primarily by the
three-dimensional carrier-flow motion rather than by gravitational
settling.

The inertial-particle data show a markedly different behavior. In the
DNSs, $\theta_g$ decreases systematically with increasing $\St\Ro$,
from angles characteristic of flow-dominated motion at small
$\St\Ro$, towards values close to zero at the largest $\St\Ro$.
Increasing inertia and gravitational drift therefore progressively
align the particle velocity with gravity. The experimental data exhibit
the same overall tendency, although with larger scatter and a less
monotonic evolution. Over the experimentally accessible range, the
particles also remain less strongly aligned with gravity than most of the inertial particles in the DNSs.

The PDFs of $\theta_g$ show that this behavior is not
restricted to the mean orientation. The experimental tracer PDFs (shown as a reference) in
Fig.~\ref{fig:angle_gravity}(b) are broad, consistent with the range
of trajectory directions generated by the VK circulation. The PDFs of experimental particles, in comparison, peak at smaller angles for increasing $\St \Ro$. In the DNSs
(Fig.~\ref{fig:angle_gravity}(c)), the distributions change similarly but more strongly with $\St\Ro$: at small $\St\Ro$ they span a broad range of angles,
whereas increasing $\St\Ro$ progressively shifts the probability
towards $\theta_g=0$. The evolution of the mean angle therefore
reflects a substantial redistribution of the orientation statistics.

These observations provide a geometrical description of the
competition between carrier-flow advection and gravitational settling.
At small $\St\Ro$, particle motion retains a strong contribution from
the carrier flow, and can deviate substantially from the vertical
direction. As $\St\Ro$ increases, gravitational drift becomes
increasingly important and the trajectories become more vertically
oriented. At intermediate values, neither contribution dominates
completely, leaving particle motion sensitive to both gravitational
settling and the spatial organization of the carrier flow.

\begin{figure}
    \centering
    \includegraphics[width=\linewidth]{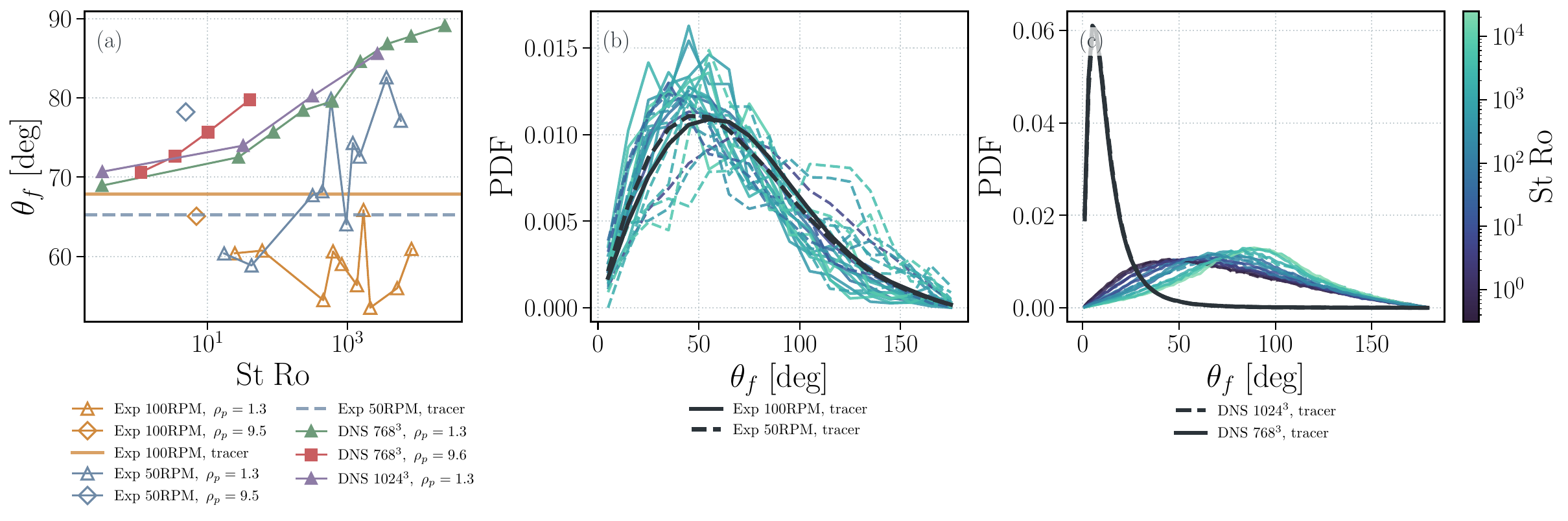}
    \caption{Orientation of the particle velocity relative to the local
    time-averaged carrier-flow velocity.
    \textbf{(a)} Mean angle
    $\theta_f=\angle(\mathbf{v}_p,\overline{\mathbf{u}})$ as a
    function of $\St\Ro$ for experiments and simulations.
    \textbf{(b)} Probability density functions of $\theta_f$ for the
    experimental particle populations.
    \textbf{(c)} Probability density functions of $\theta_f$ for the
    numerical particle populations, with the corresponding $\St\Ro$
    indicated by the colormap. Numerical and laboratory tracer statistics are included
    as a reference. Here $\overline{\mathbf{u}}(\mathbf{x})$ denotes
    the local time-averaged carrier-flow velocity in the corresponding
    configuration.}
    \label{fig:angle_flow}
\end{figure}

A complementary view is provided by Fig.~\ref{fig:angle_flow}, which
considers
\begin{equation}
    \theta_f
    =
  \langle  \angle(\mathbf{v}_p,\overline{\mathbf{u}}) \rangle,
\end{equation}
the angle between the particle velocity and the local time-averaged
carrier-flow velocity $\overline{\mathbf{u}}(\mathbf{x})$. The use of
a spatially dependent velocity field is important for both
configurations and particularly for the TG simulations: although their
global mean vertical velocity vanishes, the Taylor--Green forcing
produces persistent spatially organized vortical structures within each
subcell, reminiscent \nuevo{of} those in the experimental VK flow.

The behavior of $\theta_f$ complements that of $\theta_g$. As shown
in Fig.~\ref{fig:angle_flow}(a), the particle velocities in the DNSs become
progressively less aligned with the local time-averaged carrier flow as
$\St\Ro$ increases, with the mean value of $\theta_f$ approaching
approximately $90^\circ$ at the largest values considered. Together
with the simultaneous decrease of $\theta_g$ in
Fig.~\ref{fig:angle_gravity}(a), this shows a progressive transition
from trajectories strongly influenced by the organized carrier flow, 
towards trajectories whose direction is increasingly set by gravity.
The experimental behavior is less monotonic. The particle populations
remain within a narrower range of $\theta_f$, and exhibit appreciable
variations between particle sizes and forcing conditions. It also shows one of the limitations of trying to model particles, even if disperse and one-way coupled, with point-particle models that have only one parameter to describe particles' inertia. The laboratory behavior is
consistent with particles continuing to interact with the strongly
inhomogeneous VK circulation throughout the experimentally accessible
range, albeit with a weak mean tendency towards larger $\theta_f$ with increasing $\St \Ro$.

The corresponding PDFs in Fig.~\ref{fig:angle_flow}(b)  reflect
the broad range of orientations associated with the VK flow, whereas
the DNS distributions in Fig.~\ref{fig:angle_flow}(c) evolve from
broad distributions at small $\St\Ro$, unlike the tracer ones (mean $\theta_f\simeq14^\circ$), towards distributions
concentrated around $\theta_f\simeq90^\circ$ at large $\St\Ro$.
Figures~\ref{fig:angle_gravity} and \ref{fig:angle_flow} therefore
describe complementary aspects of a continuous transition. At small
$\St\Ro$, particle motion retains a strong imprint of the organized
carrier flow. At large $\St\Ro$, gravitational settling increasingly
sets the trajectory direction, particularly in the DNSs. Between these
limits, gravitational drift and large-scale advection remain
simultaneously important.

This geometrical picture helps explain why $\St\Ro$ organizes the
settling modification without producing a universal collapse. Changing
$\St$ and $\Ro$ not only modifies the dynamical response of a
particle to the local flow, but it also changes its trajectory through the
inhomogeneous velocity field. Consequently, particles with different
parameters can encounter different regions of the large-scale
circulation and different carrier-flow velocities along their
trajectories. The contribution of the organized flow to particle
transport is therefore coupled to the particle dynamics.
This is relevant to both configurations. The global
mean vertical velocity of the TG flow repeats (mirror reflected) in the entire domain, and its large-scale
organization contains spatially alternating regions of upward and
downward motion that can be sampled differently by settling particles.
In the VK flow, the persistent mean circulation likewise contributes
to the laboratory-frame particle velocity according to the trajectories
followed through the apparatus. Thus, the relevant mean carrier-flow
velocity can play a significant (and different) role in the settling.

In spite of differences in the large-scale flow, the common qualitative evolution observed in the two configurations
suggests that the competition between gravitational settling and
large-scale advection is robust to substantial differences in forcing
and boundary conditions. The quantitative differences, however,
demonstrate the limitations of a similarity description based only on
$\St$ and $\Ro$, associated also with limitations of the point-particle model. These parameters characterize particle inertia and
gravitational drift relative to turbulent scales, but contain no
information about the geometry of the large-scale flow, the finite size of the particles, or how the flow is
sampled by these particles.

The geometrical interpretation above therefore suggests that the orientation
statistics, in spite of the limitations and the difference between the experiments and the DNSs, may provide a way of quantifying the competition between
particle drift and turbulent advection. In particular, the progressive alignment
with gravity observed in Figs.~\ref{fig:angle_gravity} and~\ref{fig:angle_flow} raises the question of whether this
behavior can be described without explicitly resolving the detailed geometry
of each trajectory through the carrier flow. We address this question in the next section in two
steps. We first introduce a statistical model that relates the distribution of
particle-velocity orientations to the mean particle drift and to the amplitude
and anisotropy of its velocity fluctuations. After verifying that experiments and simulations are consistent with this approach, we then examine whether the
fluctuation amplitude itself can be predicted from the particle response and
the spatial correlation properties of the carrier flow. This provides a route
from the geometrical observations above towards a more systematic description of
particle-trajectory orientation.

%
%
%

\section{Statistical model for the particle-velocity orientation\label{secV}}

\subsection{A simple model for the gravitational settling strength and orientation}

The results above suggest that the orientation of particle trajectories reflects a competition between the mean particle drift, primarily associated with gravitational settling, and velocity fluctuations arising from the interaction with the organized mean flow and turbulence. To quantify this competition, we introduce a simple statistical model for the particle-velocity orientation. The model aims at showing that the observed orientation distributions can be reproduced using only the mean particle velocity, and the amplitude and anisotropy of its fluctuations, therefore reducing much of the geometrical complexities of each of the two flows considered.

We first decompose the instantaneous particle velocity into a mean drift and a fluctuating contribution such that
	\begin{equation}
		\mathbf v_p
		=
		\mathbf V_{\rm drift}
		+
		\mathbf v',
		\qquad
		\mathbf V_{\rm drift}
		=
		\left\langle\mathbf v_p\right\rangle ,
		\qquad
		\left\langle\mathbf v'\right\rangle=0 .
		\label{eq:vdecomp}
	\end{equation}
For each particle dataset, the mean drift defines a fixed drift direction
$\hat{\mathbf d}=\mathbf V_{\rm drift}/|\mathbf V_{\rm drift}|$, 
whereas the instantaneous particle-velocity direction is given by $\hat{\mathbf v}_p=\mathbf v_p/|\mathbf v_p|$.
	
The fluctuating velocity of the particles in laboratory experiments and in simulations tends to be close to Gaussian \nuevo{(see Fig.~\ref{fig:pdf_vel} for the experiments)}, with zero mean as it follows from Eq.~\eqref{eq:vdecomp}, and in the presence of gravity with axisymmetric covariance about $\hat{\mathbf d}$. Using $\sigma_\perp$ for the RMS velocity fluctuations in the directions perpendicular to the mean drift, and $\sigma_\parallel$ for the fluctuations along $\hat{\mathbf d}$, then the PDF of the instantaneous particle velocity is
	\begin{equation}
		P(\mathbf v_p)
		=
		\frac{1}{(2\pi)^{3/2}\sigma_\perp^2\sigma_\parallel}
		\exp\left[
		-\frac{1}{2}
		\left(
		\frac{v_1^2+v_2^2}{\sigma_\perp^2}
		+
		\frac{(v_3-|\mathbf V_{\rm drift}|)^2}
		{\sigma_\parallel^2}
		\right)
		\right].
		\label{eq:gaussian_v}
	\end{equation}
The \nuevo{subindices} 1, 2 and 3 here correspond to the velocity components in a fixed reference frame with the third axis parallel to $\hat{\mathbf d}$. We can then introduce two parameters,
	\begin{equation}
		\Lambda
		=
		\frac{|\mathbf V_{\rm drift}|}{\sigma_\perp},
		\qquad
		\epsilon
		=
		\frac{\sigma_\parallel}{\sigma_\perp},
		\label{eq:params}
	\end{equation}
where $\Lambda$ quantifies the strength of the mean drift relative to 
the transverse (to $\hat{\mathbf d}$) velocity fluctuations, and $\epsilon$ measures the anisotropy of the fluctuations.

We can define $\alpha$ as the angle between the instantaneous particle velocity and the mean drift, given by 
$\cos\alpha=\hat{\mathbf v}_p\cdot\hat{\mathbf d}$. 
The PDF for $\alpha$, $f(\alpha,\Lambda,\epsilon)$, is a projected Gaussian, which is obtained by projecting the Gaussian velocity PDF in Eq.~\eqref{eq:gaussian_v} onto the unit sphere \cite{HernandezStumpfhauser2017}, and its dependence on the particle dynamics enters only through $\Lambda$ and $\epsilon$.
Defining $\theta_0$ as the angle between the mean drift and gravity, with 
$\cos\theta_0=\hat{\mathbf d}\cdot\hat{\mathbf g}$, it follows that $\cos\alpha = \cos\theta_g\cos\theta_0 + \sin\theta_g\sin\theta_0\cos\varphi$, where $\varphi$ is the azimuthal angle about the gravity direction, and $\theta_g$ is the instantaneous angle between the particle velocity and gravity as before, which fluctuates around the mean drift orientation. Then, only from the values of $\Lambda$, $\epsilon$ and $\theta_0$ determined from the experiments or the simulations, the assumption that the PDF of ${\bf v}_p$ is Gaussian and axisymmetric can be used to estimate a PDF of $\theta_g$. In particular, it follows that
	\begin{equation}
		\left\langle\hat{\mathbf v}_p\right\rangle
		=
		R(\Lambda,\epsilon)\hat{\mathbf d},
		\label{eq:Rdef}
	\end{equation}
where $R(\Lambda,\epsilon)=2\pi\int_0^\pi f(\alpha,\Lambda,\epsilon) \cos\alpha\sin\alpha\,d\alpha$. Projection onto the gravity direction then gives
	\begin{equation}
		\left\langle\cos\theta_g\right\rangle
		=
		R(\Lambda,\epsilon)\cos\theta_0 .
		\label{eq:Rfactor2}
	\end{equation}
The factor $R$ therefore quantifies a directional coherence of the particle motion about the mean drift. When fluctuations dominate ($\Lambda\ll1$, as in the case shown in Fig.~\ref{fig:plot_lucia}(a)), the instantaneous directions are broadly distributed and $R$ approaches zero. 
Conversely, when the mean drift dominates ($\Lambda\gg1$, as in the case in Fig.~\ref{fig:plot_lucia}(f)), the particle velocity becomes increasingly aligned with $\hat{\mathbf d}$ and $R$ approaches unity.

	\begin{figure}[t!]
		\centering
		\includegraphics[width=\linewidth]{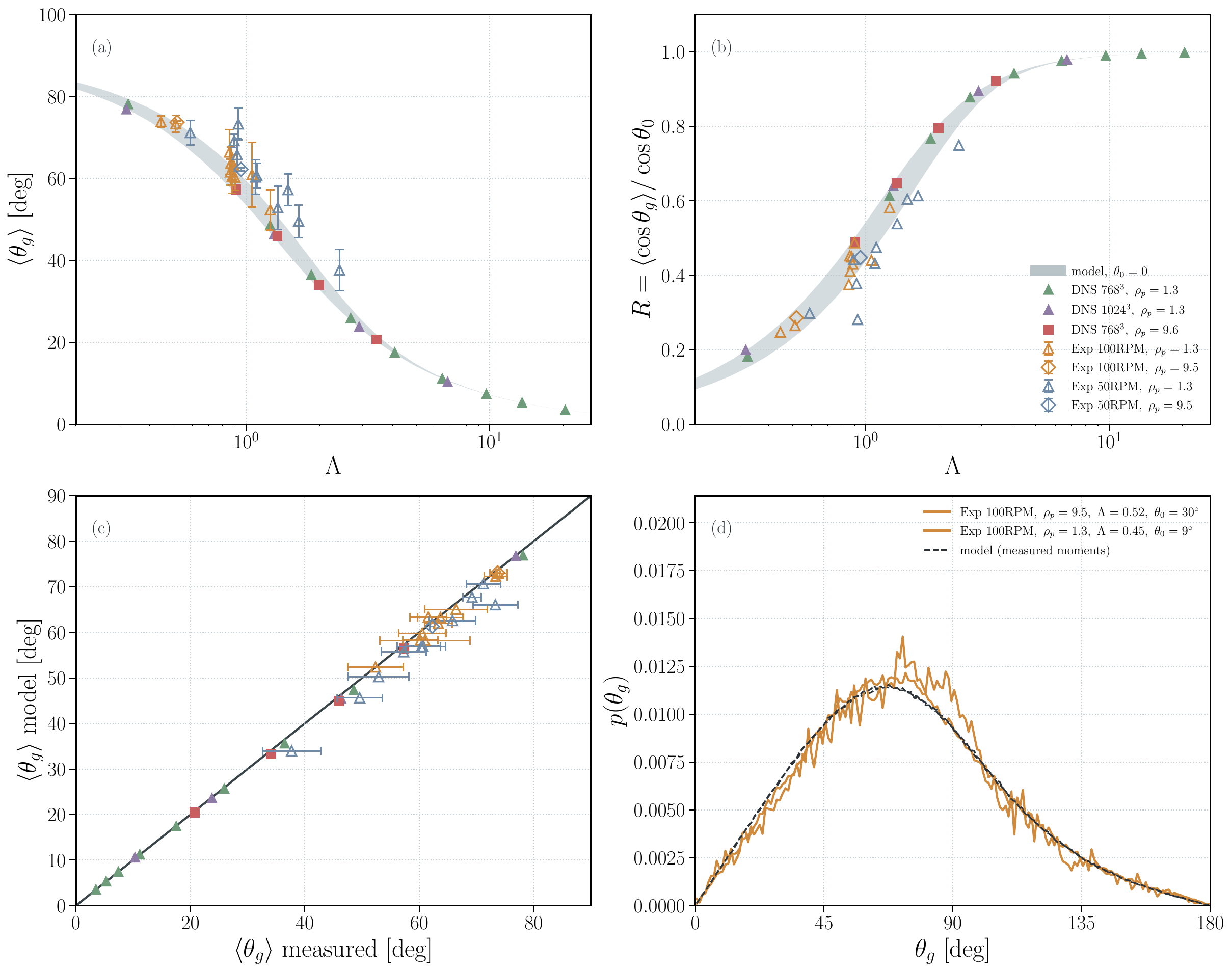}
		\caption{Orientation statistics of the DNSs and experimental datasets compared with the model. \textbf{(a)} Mean angle to gravity as a function of
		$\Lambda$. The shaded band are the values predicted by the model evaluated at $\theta_0=0$ over the range of
		$\epsilon$ covered by the data. The
		experimental points lie above the $\theta_0=0$ band as their
		measured mean particle-velocity direction is tilted relative to gravity. \nuevo{\textbf{(b)} The exact factorization of Eq.~(\ref{eq:Rfactor2}): removing the geometric factor $\cos\theta_0$ collapses both datasets onto the single curve $R(\Lambda,\epsilon)$. \textbf{(c)} Model prediction against measurement for all datasets; the line has slope 1. Error bars are standard errors.}
		\textbf{(d)} Measured distributions $p(\theta_g)$ for the two
		best-sampled experimental datasets, one per density ratio, against the
		model evaluated with the moments ($\Lambda$, $\epsilon$, and $\theta_0$) of the same dataset.}
		\label{fig:angle_model}
	\end{figure}
	
Figure~\ref{fig:angle_model}(a) shows $\langle \theta_g \rangle$ for all experiments and simulations, as a function of $\Lambda$. The predicted value from the model, evaluated for $\theta_0=0$ and for the range of values of $\epsilon$ covered by the data, is indicated by the shaded gray band. Note that for this analysis only $\Lambda$ and $\epsilon$ are needed from the observations. 
The data almost collapses into one single curve, although the experiments are systematically above the simulations. 
In the DNSs, the 17 runs with gravity span $\Lambda$ from $0.32$ to \nuevo{$20.4$}, 
with $\epsilon$ between $0.73$ and $1.30$, while the mean particle 
velocity remains vertical to within $\theta_0\leq2.8^\circ$. 
The 22 experimental datasets span $\Lambda$ from \nuevo{$0.45$ to $2.42$, with $\epsilon$ between $0.74$ and $1.34$, but $\theta_0$ varies between $7^\circ$ and $45^\circ$.} The nonzero $\theta_0$ measured in the VK experiments reflects the 
direction of the mean particle velocity in the finite observation region, and also reflects the effect of seeding all the particles in the same initial region of the experimental domain. 
We can expect, for larger vessels or for more homogeneously distributed seeds, contributions from opposite parts of the circulation to cancel 
in the global mean, and decrease $\theta_0$. 
Figure~\ref{fig:angle_model}(b) shows $R(\Lambda, \epsilon) = \langle \cos \theta_g  \rangle / \cos \theta_0$; removing the $\cos\theta_0$ dependence makes all the points collapse better.
	
In Figure~\ref{fig:angle_model}(c) we show the agreement of each dataset with the model predicted angle. This agreement is not	restricted to the mean: Figure~\ref{fig:angle_model}(d) compares the measured distributions $p(\theta_g)$ for two experimental datasets
with the model evaluated using $\Lambda$, $\epsilon$ and $\theta_0$ from the corresponding datasets.

\subsection{A simple model for the fluctuation amplitudes}

\begin{figure}
		\centering
		\includegraphics[width=\linewidth]{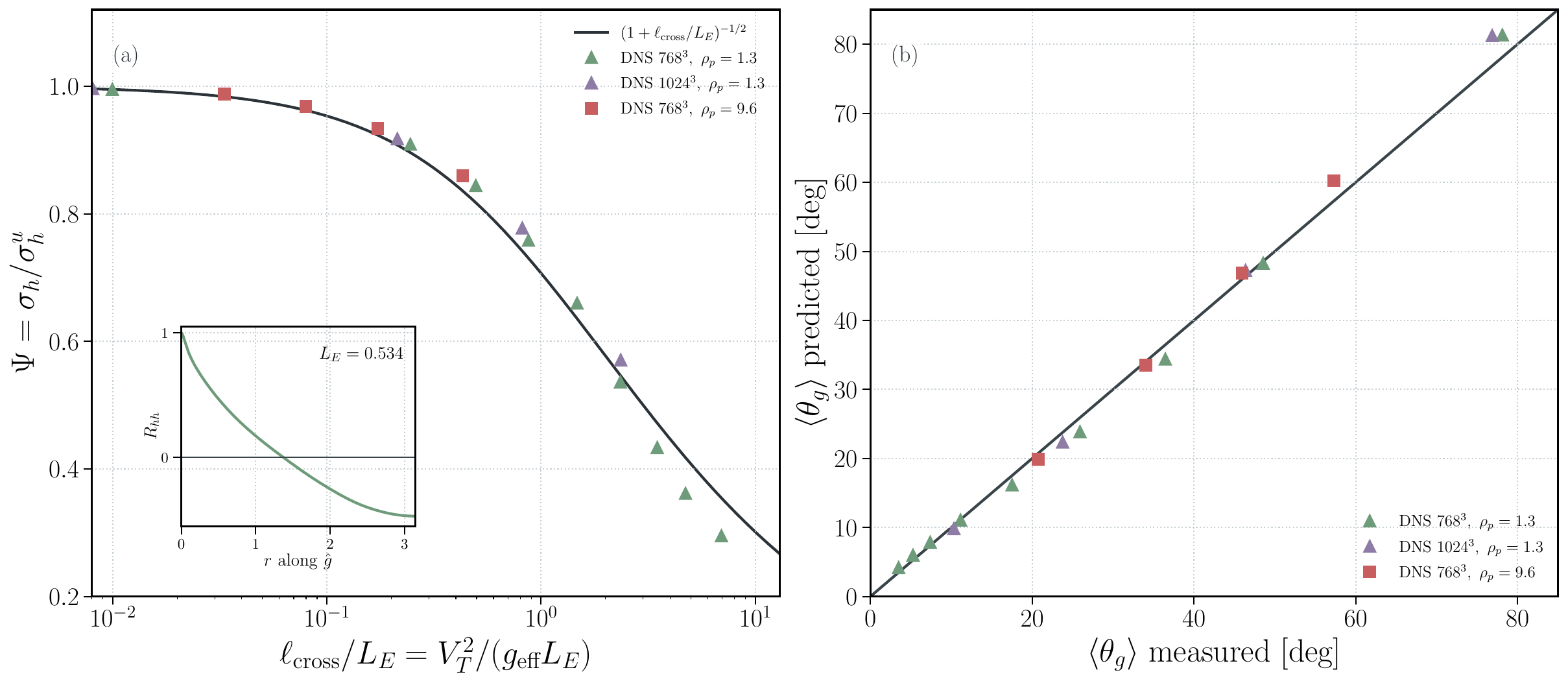}
		\caption{\textbf{(a)} Attenuation of the horizontal velocity fluctuation
			of the particles relative to that of the fluid they sample, as a
			function of the crossing length
			$\ell_{\rm cross}=V_T^2/g_{\rm eff}$ normalized by the Eulerian
			correlation length $L_E$. The curve shows Eq.~(\ref{eq:psi}). Inset: Two-point correlation of a
			horizontal velocity component in the $768^3$ simulation.
			\textbf{(b)} Mean angle to gravity predicted from the particle
			parameters and two properties of the carrier flow against the measured value; the solid line has slope 1.}
		\label{fig:psi_closure}
	\end{figure}

In the case of the numerical simulations, we can also try to predict the angle dynamics using instantaneous parameters of the flow. Note that $\Lambda$ depends on $\sigma_\perp$, which can be measured from particle data but also can be related to fluctuations of the carrier flow, which in the DNSs are accessible at each particle position. We therefore consider the horizontal particle-velocity fluctuation and the corresponding fluctuation of the fluid sampled along the particle trajectories,
	\begin{equation}
		\sigma_h
		=
		\left[
		\frac{\sigma_x^2+\sigma_y^2}{2}
		\right]^{1/2},
		\qquad
		\sigma_h^u
		=
		\left[
		\frac{(\sigma_x^u)^2+(\sigma_y^u)^2}{2}
		\right]^{1/2},
		\qquad
		\Psi
		=
		\frac{\sigma_h}{\sigma_h^u},
		\label{eq:psidef}
	\end{equation}
where the subindices $x,y$ denote the two velocity components perpendicular to gravity. 
Therefore $\sigma_h$ is defined relative to gravity whereas $\sigma_\perp$ is defined relative to the mean drift. 
In practice, as in the simulations $\theta_0$ is small, the $\sigma_x$ and $\sigma_y$ fluctuations are similar to $\sigma_1$ and $\sigma_2$ discussed before. Also, the superindex $u$ denotes that the fluctuations are computed using the fluid velocity instead of ${\bf v}_p$.

We can obtain a first-order prediction of the particle response by linearizing the equation of motion about the drift. The horizontal fluctuation obeys a first-order transfer function $|H(\omega)|^2=(1+\omega^2\tau_{\rm eff}^2)^{-1}$, where $\tau_{\rm eff}$ is the particles effective response time \cite{Angriman2020}. The simplest model for the horizontal fluid velocity sampled along the particle trajectories is an exponential autocorrelation,
	\begin{equation}
		C_h^u(\tau)
		=
		(\sigma_h^{u})^2
		\exp\left(-\frac{|\tau|}{T_{\rm cross}}\right),
		\label{eq:autocorr}
	\end{equation}
	where $T_{\rm cross}$ is the correlation time experienced by the particle
	as it moves through the spatially varying flow (note that this is not the Lagrangian integral time $T_L$ of the fluid). Combining the yielded spectrum for this correlation function with $H(\omega)$ gives
	\begin{equation}
		\Psi^2
		=
		\frac{1}{(\sigma^u_h)^2}
		\int_0^\infty
		E_h^u(\omega)
		|H(\omega)|^2\,d\omega
		=
		\frac{1}{1+\tau_{\rm eff}/T_{\rm cross}}.
		\label{eq:filter}
	\end{equation}
$T_{\rm cross}$ is then related with the spatial decorrelation of the fluid velocity along a particle trajectory, and $\tau_{\rm eff}/T_{\rm cross}$ plays the role of an effective Stokes number.

During a time interval $\tau$, the particle moves relative to the surrounding fluid by a distance of order $r(\tau)\simeq |\mathbf w| \, \tau$, where $\mathbf w=\mathbf v_p-\mathbf u$ is the instantaneous slip velocity. If the spatial correlation of the fluid velocity decays over an Eulerian correlation length $L_E$, the correlation is therefore lost when $|\mathbf w| \, T_{\rm cross} \simeq L_E \quad$, and therefore we can estimate $T_{\rm cross} \simeq L_E / |\mathbf w|$. 
The distance traveled by the particle relative to the surrounding fluid during one effective response time is also estimated as $\ell_{\rm cross} \simeq \tau_{\rm eff}|\mathbf w|$. 
In our configuration with gravity, the effective response time and the characteristic slip velocity are related to the still-fluid terminal velocity $V_T$. The steady settling balance gives $\tau_{\rm eff}=V_T / g_{\rm eff}$, with $g_{\rm eff} = g(1-\rho_f/\rho_p)$, and $|\mathbf w|\simeq V_T$, so that
	\begin{equation}
		\Psi
		=
		\left[
		1+\frac{\ell_{\rm cross}}{L_E}
		\right]^{-1/2}
		\simeq
		\left[
		1+\frac{V_T^2}{g_{\rm eff} \, L_E} \right]^{-1/2}.
		\label{eq:psi}
	\end{equation}
Here $V_T$ is obtained from the same nonlinear drag law used in the simulations, Eq.~(\ref{eq:NLD}). Thus $\ell_{\rm cross}$ is determined by the particle and fluid parameters entering the terminal-velocity problem: $d_p$, $\rho_p/\rho_f$, $\nu$, $g$, and the specified drag law. The approximation $|\mathbf w|\simeq V_T$ is compatible with what we see in the simulations. Figure~\ref{fig:psi_closure}(a) compares Eq.~(\ref{eq:psi}) with the measured attenuation of velocity fluctuations $\Psi$.

	\begin{figure}
		\centering
		\includegraphics[width=\linewidth]{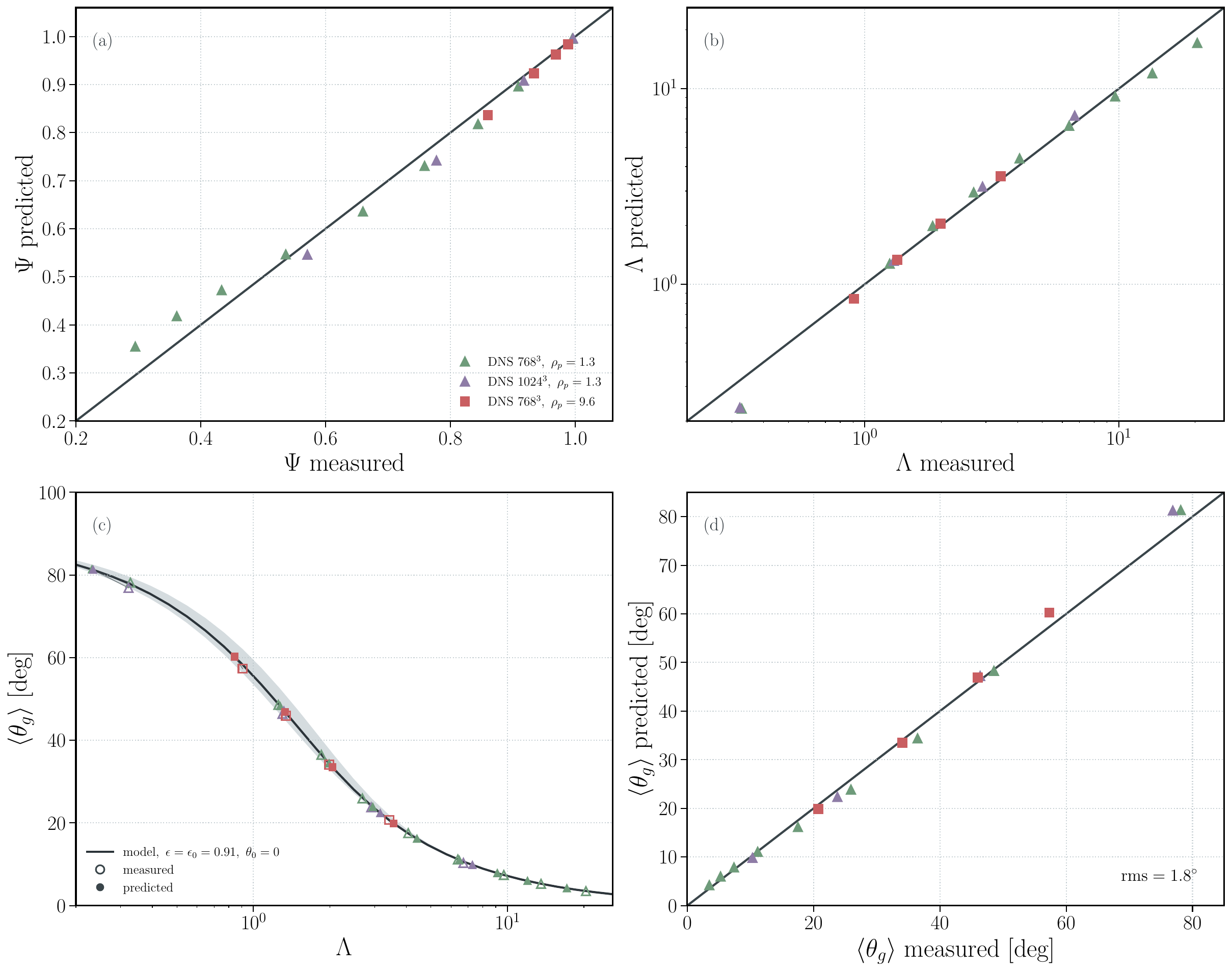}
		\caption{The model evaluated for the $17$ DNS runs with
		gravity. Every quantity plotted on the ordinate follows from the particle parameters entering the terminal-velocity problem from two properties of the carrier flow ($L_E$ and $\sigma_h^u$), and from the
		anisotropy $\epsilon_0=0.91$, taken as the mean measured value of the $768^3$ runs, with $\theta_0=0$ in all cases.
		\textbf{(a)} Attenuation predicted by Eq.~(\ref{eq:psi}) against the
		measured $\Psi=\sigma_h/\sigma_h^u$.
		\textbf{(b)} Drift-to-fluctuation ratio predicted by
		Eq.~(\ref{eq:lampredfull}) against the measured
		$\Lambda$.
		\textbf{(c)} Mean angle to gravity as a function of $\Lambda$. Open symbols are the measurements, placed at the measured $\Lambda$; filled symbols are the predictions, placed at their corresponding values; the shaded area denotes values accessible by the model given the fluctuations. The solid curve is the model for the best $\epsilon$ and $\theta_0=0$.
		\textbf{(d)} Predicted against measured $\langle\theta_g\rangle$.
		\nuevo{In (a), (b) and (d) the lines have slope 1.} Symbols are as in Fig.~\ref{fig:psi_closure}.}
		\label{fig:angle_apriori}
	\end{figure}
    
Using Eq.~(\ref{eq:psi}), assuming $\sigma_\perp\simeq\sigma_h$ and $\sigma_h=\Psi\,\sigma_h^u$, as well as replacing $|\vec{V}_{\rm drift}|$ by the still-fluid terminal velocity, we can obtain an expression for $\Lambda$ using only the particle parameters and two properties of the carrier flow, $L_E$ and the amplitude of the fluid horizontal turbulent fluctuations $\sigma_h^u$,
	\begin{equation}
		\Lambda_{\rm pred}
		=
		\frac{V_T}{\sigma_h^u}
		\left[
		1+\frac{V_T^2}{g_{\rm eff}L_E}
		\right]^{1/2}.
		\label{eq:lampredfull}
	\end{equation}
Figure~\ref{fig:angle_apriori}(a) shows the attenuation of the velocity fluctuations by the particle inertia predicted by Eq.~(\ref{eq:psi}), versus the measured $\Psi$, \nuevo{with a mean absolute relative difference of $4.3\%$ over the 17 runs.} Figure~\ref{fig:angle_apriori}(b) shows the predicted value of $\Lambda$ against the value observed in the DNSs. \nuevo{Figure~\ref{fig:angle_apriori}(c) shows} where the points predicted using the predicted $\Psi$ and $\Lambda_{\rm pred}$ fall in the $\langle \theta_g \rangle (\Lambda)$ diagram, against the measured points and the model for the angle. Finally, Figure~\ref{fig:angle_apriori}(d) contrasts the predicted $\langle\theta_g\rangle$ against the measurement value in all DNSs. The results indicate that many relevant values to study settling in the presence of mean flows can be obtained from turbulence characteristic values and particle parameters, and that simple statistical models can be used to reduce the effect of the mean flow to changes in the alignment between the particle velocity, the mean flow and gravity.

\section{Conclusions}
\label{sec:conclusions}

In this work we investigated inertial-particle settling in turbulent
flows containing persistent large-scale structures, by combining
experiments in a von K\'arm\'an (VK) flow with direct numerical
simulations of (point) particle-laden Taylor--Green (TG) turbulence. \nuevo{During their first descent through the VK flow, the particles mostly settle more slowly than in quiescent fluid at lower forcing, whereas at higher forcing several populations show no significant modification and the $1.41$~mm particles settle faster. The simulations reveal an evolution from settling enhancement at small $\St\Ro$ towards weaker enhancement and hindrance at larger $\St\Ro$, while the experiments, which cover intermediate and large $\St\Ro$, show predominantly hindrance.} Thus,
$\St\Ro$ provides a useful first-order organization of the settling
dynamics even in the presence of a mean flow, but not a universal similarity description.

The residual differences between datasets can be interpreted through
the geometry of the particle trajectories. Increasing $\St\Ro$
progressively aligns particle motion with gravity while reducing its
alignment with the organized carrier flow. This shows that particle
parameters affect not only the response to the local turbulence, but
also the trajectories through the large-scale structures and hence the
carrier-flow velocities sampled by the particles.

We showed that the orientation can be described by a
statistical model based on the mean particle drift and the amplitude
and anisotropy of its velocity fluctuations. Using only the first two
moments of the particle velocity, the model quantitatively reproduces
the experimental and numerical orientation statistics without
adjustable parameters. For the DNS, the fluctuation amplitude can
further be related to a crossing length, representing the distance
traveled relative to the surrounding fluid during an effective
particle response time, and to the Eulerian correlation length of the
carrier flow. This provides a predictive description of the mean
particle-trajectory orientation from particle parameters and
carrier-flow properties.

Overall, these results show that inertial-particle settling in strongly
inhomogeneous turbulence involves a geometrical sampling problem in
addition to the mechanisms commonly considered in homogeneous
turbulence. Large-scale organization cannot, in general, be represented
by a particle-independent velocity correction, since its contribution
depends on the trajectories through the flow. The present framework
provides a route for incorporating this trajectory-dependent sampling
into predictive descriptions of particle transport in flows containing
persistent recirculations or coherent structures, as often found in geophysical flows and in other natural flows.

\section{Data availability}

The particle datasets used in this work are openly available at the CNRS database Recherche Data Gouv,
https://doi.org/10.57745/CZEIB9.
Only a subset of numerical trajectories are uploaded.

\begin{acknowledgments}
Measurements and simulations for this work were done as part of a graduate course by MO at the Departamento de F\'{\i}sica of the Facultad de Ciencias Exactas y Naturales, Universidad de Buenos Aires, supported by a visiting professor scholarship. 
The authors acknowledge support from project Anisett (ANR-25-CE51-6887). 
PC and PDF acknowledge support from UBACyT Grant No.~20020220300122BA, and from proyecto REMATE of Redes Federales de Alto Impacto, Argentina. 
  \end{acknowledgments}

\bibliography{bibliography}

\end{document}